\documentclass[superscriptaddress,
 reprint,
 amssymb, amsmath,
 aip, cha 
]{revtex4-2}
\usepackage[utf8]{inputenc}
\usepackage[T1]{fontenc}
\usepackage{amsmath}
\usepackage{amsfonts}
\usepackage{amssymb}
\usepackage{graphicx}
\usepackage{bm}
\usepackage{grffile} 
\usepackage{dcolumn}
\usepackage{lipsum}
\usepackage{multirow}
\usepackage{tabularx}
\usepackage{booktabs}
\usepackage{tikz}
 
\usepackage{pifont}
\usepackage{enumitem}

\usepackage{url}
\usepackage{listings}
\DeclareMathOperator*{\argmin}{arg\,min}

\newcommand{\bb}[1]{\bm{#1}}

\renewcommand*{\u}{{\bb{u}}} 
\renewcommand*{\v}{{\bb{v}}} 
 
\newcommand*{\w}{{\bb{w}}} 
\newcommand*{\W}{{\bb{W}}} 
\renewcommand*{\a}{{\bb{a}}} 

\newcommand*{\Win}{\bb{W}^{(\rm{in})}} 
\newcommand*{\bin}{\bb{b}^{(\rm{in})}} 
\newcommand*{\Psib}{{\bb{\Psi}}}
\newcommand*{\Phib}{{\bb{\Phi}}}
\newcommand*{\varphib}{{\bb{\varphi}}}
\newcommand*{\Sigmab}{{\bb{\Sigma}}}
\newcommand*{\U}{{\bb{U}}} 
\newcommand*{\V}{{\bb{V}}}
\newcommand*{\X}{{\bb{X}}}
\newcommand*{\Y}{{\bb{Y}}}
\newcommand*{\R}{{\mathbb{R}}}
\newcommand*{\E}{{\mathbb{E}}}
\newcommand*{\I}{{\bb{I}}}
\newcommand*{\A}{{\bb{A}}}
\renewcommand*{\O}{{\mathcal{O}}}
\newcommand*{\Winv}{{\bb{W}}_{\rm{inv}}}
\newcommand*{\Wtrans}{{\bb{W}}_{\rm{tra}}} 
\newcommand*{\Wsvd}{{\bb{W}}_{\rm{svd}}}

\graphicspath{{}}

\begin{document}


\title{Forecasting of dynamical systems with random feature maps: on numerical solvers, sampling methods and activation functions}

\author{Don Cheung}
 \email{donald.cheung@sydney.edu.au}
 \affiliation{\mbox{School of Mathematics and Statistics, The University of Sydney, Sydney, NSW 2006, Australia}}
\author{Pinak Mandal}
 \email{pinak.mandal@acads.iiserpune.ac.in}
 \affiliation{\mbox{Indian Institute of Science Education and Research, Pune, India}}
\author{Georg~A. Gottwald}
 \email{georg.gottwald@sydney.edu.au}
 \affiliation{\mbox{School of Mathematics and Statistics, The University of Sydney, Sydney, NSW 2006, Australia}}

\date{\today}


\begin{abstract}
Random feature maps have recently been shown to computationally efficiently learn surrogate maps for chaotic dynamical systems with forecast skills exceeding those of more complex architectures. Here we address several issues that may guide users in the implementation. First, we show that expressing the explicit least-square solution for the learnable outer weights using a singular value decomposition of the feature map achieves a remarkable increase in the forecasting horizon of over $50\%$ compared to methods that are explicitly solving the normal equation, breaking previous records in the literature. Further, this allows for a non-regularized solution in the underparametrized case, typical for applications in low-dimensional systems. We further compare a Bayesian optimization strategy and a hit-and-run algorithm to sample the internal weights from more expressive nonlinear regions of the activation function. We found that Bayesian optimization leads to more diverse internal weights and features which is particularly advantageous for smaller feature dimensions. We further show that the choice of the activation function is less important, and the usually employed $\tanh$-function performs equally well as a Gaussian Error Linear Unit (GELU). 
\end{abstract}

\maketitle


\begin{quotation}
Learning the flow map of a complex chaotic dynamical system for a specified time step is a formidable task. Being able to learn a surrogate map has immense practical advantages. Simulating the full nonlinear dynamical system may be computationally costly, requiring small time steps to ensure numerical stability. On the other hand, once trained the application of the surrogate model is cheap. Maybe surprisingly, simple network architectures such as random feature maps, reservoir computers and next generation reservoir computers have been shown to outperform their more involved, harder to train network architectures that rely on costly optimization~\cite{PathakEtAl18,Bollt21,GauthierEtAl21,MaGo25,SchoeWhEtAl26}. Given their observed excellent forecast skill, it is important to explore how to best implement these simple architectures without resorting to costly optimization strategies. In the context of next generation reservoir computers, it has already been recognized by \citet{DosSantosBollt25} that solving the least-square regression problem via a singular value decomposition is advantageous. Here we focus on random feature maps (RFMs) which can be viewed as a single hidden layer neural network where the weights of the hidden layer are not learned but instead drawn from a specified but arbitrary distribution. We show that, as for the next generation reservoir computers, employing a singular value decomposition to determine the outer weights significantly improves performance. We further show that if the internal weights of the hidden layer are drawn using a Bayesian optimization routine the forecast skill is superior to when they are drawn conditionally to map out the nonlinear region of the activation function. The actual choice of the activation function, we find, is less relevant, provided that it contains a sufficiently large nonlinear range. With the guidelines, RFMs provide the best forecast skill for the Lorenz 1963 system to the best of our knowledge.   
\end{quotation}


\section{Introduction}

The advent of advanced machine learning tools has transformed our capability to design powerful surrogate models capable of predicting the future states of dynamical systems with unprecedented forecast skill~\cite{LeSchraEtAl23,NoWiSchl23,PiArEtAl2025,PrGe26}. Once trained, these models can be run at a fraction of the cost required to integrate the full dynamical system. Machine learning enhanced numerical weather forecasting provides a striking example of this endeavour~ \cite{BiEtAl23,LamEtAl23,PriceEtAl24}.

Whereas modern weather forecasting models employ advanced complex network architectures, it has recently been recognized that, maybe surprisingly, simple architectures provide an attractive alternative that often perform better than their more complex models with a significantly reduced learning cost~\cite{MaGo25,SchoeWhEtAl26}. A particularly attractive network architecture is given by random feature maps~\cite{RahimiRecht08} which can be viewed as a single layer feedforward network for which the weights of the hidden layer are prescribed from some random user-specified distribution. This renders the learning process as a least-square regression problem with an explicit solution. Random feature maps have achieved excellent forecast skill for dynamical systems~\cite{GottwaldReich21a,NelsenStuart21,LevineStuart22,DunbarEtAl24,MaGo25,MaGoNi26}, and are capable of respecting underlying geometric information in, for example, Hamiltonian and Lie-Poisson systems~\cite{FrankGottwald26}. They are closely related to the more complex architectures of reservoir computers~\cite{Jaeger02,PathakEtAl18,nakajima2021reservoir} and of next generation reservoir computers~\cite{GauthierEtAl21,Bollt21}. 

Random feature maps enjoy the universal approximation property, allowing, in principle, for an arbitrarily good approximation of any continuous function~\cite{Cybenko89,ParkSandberg91,Barron93,RahimiRecht08b}. However, when implementing them to learn a surrogate model of a dynamical system from a finite amount of observational data, one is left with several choices that have a significant impact on their performance. In particular, we consider here the following practically relevant questions: (i) what numerical method should be used to solve the least-square regression problem, (ii) from what distribution should we draw the internal weights and (iii) what activation function should be used?
The need to address these questions has been identified as being crucial for ensuring reliable forecast skill of learned surrogate models. First, the choice of the formulation of the explicit least-square solution is crucial for the auto-regressive application of the learned one-step surrogate map over a large number of steps. It has been recently recognized that a singular value decomposition is advantageous in controlling eventual numerical instabilities~\cite{DosSantosBollt25}. Furthermore, small errors in the surrogate map caused by, for example, regularization biases can lead to significantly different forecast behaviour in chaotic dynamical systems which exhibit sensitivity to small changes in the initial conditions. Second, the internal weights are typically chosen from some specified distribution such as uniform or Gaussian distributions.  Recently, there has been an increased interest in optimizing the choice. Given a Gaussian or uniform distribution, Bayesian optimization has been used to tune the hyperparameters, including the regularization parameters~\cite{LevineStuart22,DunbarEtAl24}. Internal weights which map the data into either the domain of the activation function that is saturated, i.e. that cannot differentiate between different inputs, or into the approximately linear region, are diminishing the expressibility of the random feature map. Based on this insight, a computationally cheaper alternative has recently been introduced in which the internal weights are conditionally sampled using a hit and run algorithm to be neither drawn from an almost linear nor from an almost saturated part of the activation function~\cite{MaGoNi26,MaGo25}. Thirdly and closely related to the second question, the choice of the activation function is intimately related to the kind of underlying dynamical system that can be learned by RFMs; for example, purely linear functions are not capable of learning complex nonlinear dynamical systems. 

In this work we address these issues by investigating surrogate maps for the Lorenz 1963 system~\cite{Lorenz63}. We find that the choice of how to formulate the least-square solution is crucial: choosing a singular value decomposition of the feature matrix yields significantly improved forecast skill, consistent with the results by~\citet{DosSantosBollt25}. This is particularly striking in the well underparametrized case, typical for RFMs, when regularization is not needed for the singular value decomposition formulation, whereas other formulations based on inverting design matrices require a non-zero regularization parameter for stability reasons. Maybe surprisingly, we find that in cases when regularization is not required internal weights which are drawn by Bayesian optimization outperform those that are drawn to sample from the highly nonlinear region of the activation function which were previously shown to lead to excellent forecasting times~\cite{MaGo25}. The superior performance of internal weights sampled using Bayesian optimization is particularly striking for small feature dimensions which makes it potentially more attractive for higher-dimensional systems despite the increased computational cost of Bayesian optimization. The forecasting times achieved by employing singular value decomposition of the feature matrix combined with a Bayesian optimization to draw the internal weights are significantly larger than those achieved by any previous models existing in the literature to the best of our knowledge. 

We further establish that, provided the activation function contains a sufficient degree of nonlinearity, the particular choice does not matter for the forecast skill. In particular, we find that a $\tanh$ function and a Gaussian Error Linear Unit (GELU) yield indiscernible forecast skill. By contrast, a rectified linear unit (ReLU) that only has saturated or linear regions in its domain requires orders of magnitude more features than the more nonlinear $\tanh$- and GELU functions.

The paper is organized as follows. Section~\ref{sec:RFM} reviews the random feature map architecture. Section~\ref{sec:model} introduces the dynamical system and the valid prediction time as a diagnostic to assess the forecast skill of a learned surrogate model. Section~\ref{sec:numerics} shows numerical results for different solvers of the least-square problem of random feature maps, investigates different sampling methods to obtain the fixed random internal weights, and examines the effect of different activation functions. We conclude in Section~\ref{sec:discussion} with a discussion and an outlook.


\section{Random feature maps}
\label{sec:RFM}

\begin{figure}[tbh]
    \centering
    \includegraphics[width=0.7\linewidth]{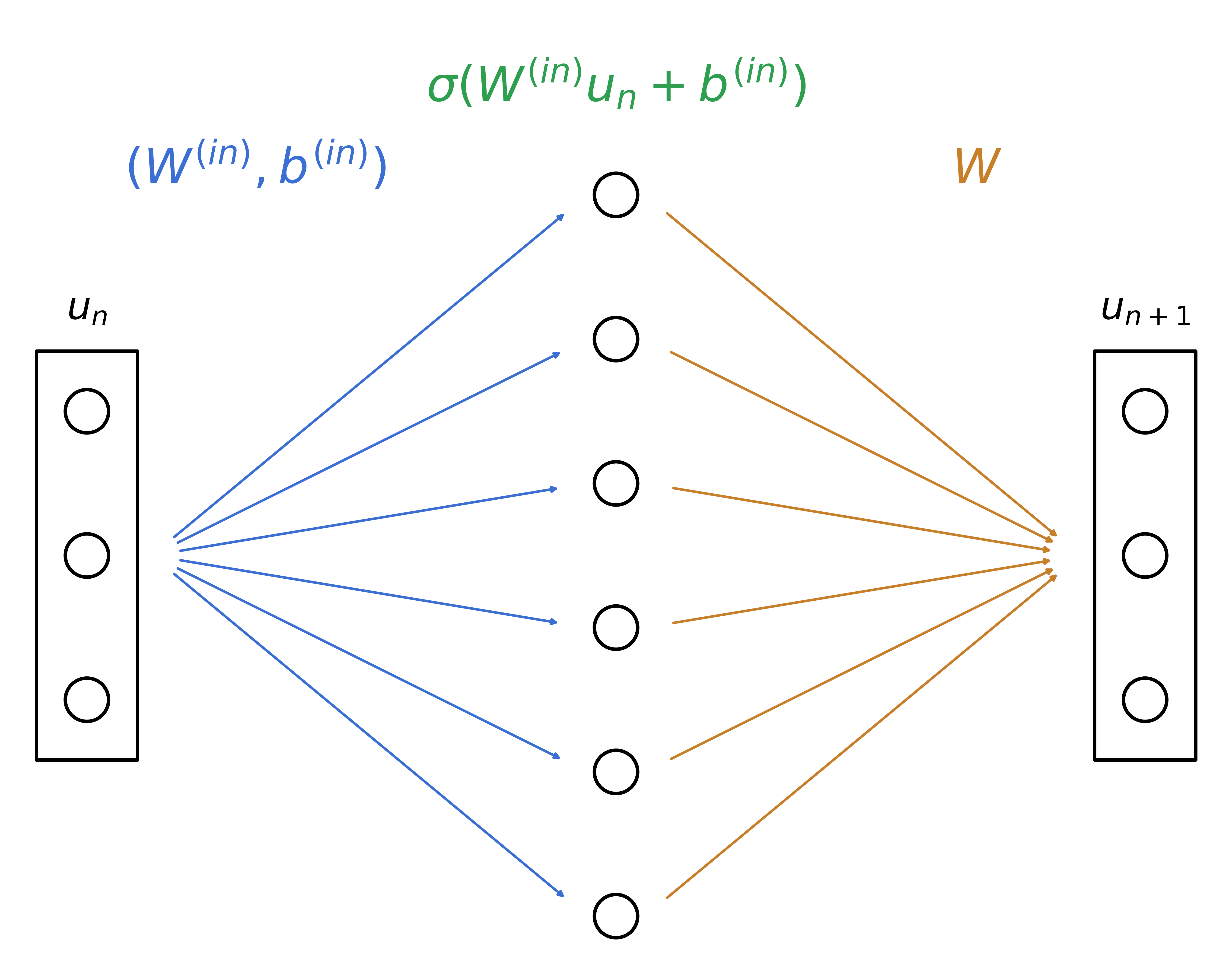}
    \caption{Schematic of an RFM as a single layer feedforward network with fixed internal weights $(\Win,\bin)$ and activation function $\sigma$.}
    \label{fig:RFMSketch}
\end{figure}

Random feature maps are feedforward neural networks consisting of a single inner layer of width $D_r$ and an external layer. The weights $\Win$ and biases $\bin$ of the inner layer are drawn from some user-defined distribution and are kept fixed. Only the external layer weights $\W$ are learned. In an RFM the input $\u$ is mapped into a larger $D_r$-dimensional space by an affine-linear transformation with the internal weights $(\Win,\bin)$. The transformed data are then evaluated componentwise by an activation function $\sigma$. These $D_r$ features are then mapped back into the lower-dimensional output space by the outer weight matrix $\W$.  A schematic of such an RFM is provided in Figure~\ref{fig:RFMSketch} and is compactly written as
\begin{align}
\u \mapsto \W\sigma{(\Win\u + \bin)},
\label{eq:rfm}
\end{align}
where $\u\in\R^D, \Win\in\R^{D_r\times D}$, $\bin\in\R^{D_r}$, and $\W\in\R^{D\times D_r}$ and $\sigma(\cdot)$ is an activation function. We shall typically use $\sigma(x)=\tanh(x)$ unless specified. Having in mind the application of learning a surrogate map for a dynamical system, we assumed here that the dimension of the input and output data are the same, $D$. However, they do not have to be equal, depending on the application.    
We use such RFMs for constructing the surrogate map 
\begin{align}
\Psib_{\Delta t}(\u_n) = \W\sigma (\Win \u_n + \bin)
\end{align}
which estimates the map of the current state $\u_{n}$ at time $t_n=n\Delta t$ to the state at the future time $\u_{n+1}$ at time $t_{n+1}=(n+1)\Delta t$. The undetermined outer weights $\W$ are learned by minimizing the regularized cost function, measuring the mismatch of the surrogate output and the observed states, with
\begin{align}
     \underset{\W}{\argmin}\;\|\W \Phib(\X) -\Y \|_F^2 + \beta\|\W\|_F^2
\label{eq:cost},
\end{align}
where $\X\in\R^{D\times N}$ contains the $N$ observations $\{\u_n\}_{n=0}^{N-1}$ across its columns and $\Y \in\R^{D\times N}$ contains the time-shifted observations $\{\u_{n+1}\}_{n=0}^{N-1}$ across its columns. The feature matrix $\Phib(\X)$ collects the output of the inner layer computed as $\u \mapsto \sigma(\Win \u + \bin)$. The cost function includes a weight decay regularization with a tuneable hyperparameter $\beta$. Here $\|\cdot\|_F$ denotes the Frobenius norm. The optimal solution to the ridge regression problem \eqref{eq:cost} is explicitly given by 
\begin{align}
\W = \Y \Phib^\top \left( \Phib \Phib^\top + \beta \I\right) ^{-1}. 
\label{eq:lsq}
\end{align}
This renders RFMs very attractive from a computational point of view as, contrary to single-layer feedforward neural networks, no backpropagation is required. 

We consider here RFMs in their vanilla version. Recently numerous improvements have been introduced such as skip connections, localisation and DeepRFMs~\cite{MaGo25}. These modifications, however, are not significant for the $D=3$-dimensional Lorenz system we will consider in this work. The quality of the learned surrogate model sensitively depends on the random initialization of the inner layer, the hyperparameter $\beta$, the activation function $\sigma$ and the numerical method employed to express the optimal solution~\eqref{eq:lsq}. To highlight the impact each of those factors has on the forecast skill is the objective of this work.


\subsection{Expression of optimal least-square solution $\W$}
\label{sec:lsq}

The only trainable weights for an RFM model are the outer weights $\W$. The explicit optimal solution~\eqref{eq:lsq} requires an inversion. This may accrue eventual numerical errors, in particular for large feature dimension $D_r$ and for possible ill-conditioned matrices. Such errors may then amplify when the surrogate map is run autoregressively to perform the forecast. We consider here three formulations for numerically solving the least squares problem that are mathematically equivalent but will be shown to perform numerically differently. 

One may be tempted to directly implement \eqref{eq:lsq} and invert the matrix using a UDU and an LU decomposition~\cite{GolubVanLoan}. We denote this solution as $\Winv$. This, however, requires explicitly forming the inverse of the symmetric $D_r\times D_r$ regularized Gram matrix $\A = \Phib\Phib^\top + \beta \I$. A numerically more stable formulation of \eqref{eq:lsq} that does not require an explicit inverse is given by
\begin{align}
\left( \Phib \Phib ^\top + \beta \I \right)^\top \W^\top = \Phib \Y^\top.
\label{eq:Wtransp}
\end{align}
This can be solved using, for example,  Cholesky factorization. However, we found that for ill-conditioned Gram matrices $\Phib\Phib^\top$ and too small regularization parameters $\beta$ the regularized Gram matrix is not positive definite due to numerical round-off errors which renders the Cholesky factorization ineffective. We therefore use a more stable UDU factorization that only assumes symmetry of the matrix. This formulation that was employed in best-in-class work~\cite{MaGo25} and we shall denote it as $\Wtrans$. Both formulations $\Winv$ and $\Wtrans$ use the normal equation of the optimization problem~\eqref{eq:cost} and therefore suffer from squared conditioning for sufficiently small regularization parameters $\beta$ for ill-conditioned feature matrices $\Phib$. It is therefore advisable to perform a singular value decomposition of the feature matrix $\Phib = \U\Sigmab \V^\top$ with left singular vectors $\U \in \R^{D_r \times D_r}$ and right singular vectors $\V \in \R^{N \times N}$ and diagonal matrix $\Sigmab \in \R^{D_r \times N}$ where the diagonal elements are the singular values $\sigma_i$ for $i=1,\ldots,{\rm{min}}(D_r,N)$ (sorted in descending order). This allows for the following compact expression of the least-square solution~\eqref{eq:lsq} with
\begin{align}
\W = \Y \V \Sigma_\beta^\dagger \U^\top,
\label{eq:Wsvd}
\end{align}
with 
\begin{align*}
{\Sigmab_\beta^\dagger}_{ii} = \begin{cases}
\frac{\sigma_i}{\sigma_i^2+ \beta} & {\textrm{for}}\;\; i=1,\ldots,{\rm{min}}(D_r,N) \\  
0 & {\rm{otherwise}}
\end{cases},
\end{align*}
which we denote as $\Wsvd$. 

Note that a possibly ill-conditioned feature matrix $\Phib$ with large condition number 
\begin{align}
\kappa(\Phib) = \frac{\rm{max}(\sigma_i)}{\rm{min}(\sigma_i)}
\label{eq:cond}
\end{align}
contributes to the solutions $\Winv$ and $\Wtrans$ quadratically in the condition number of $\W$ for the first two formulations as they explicitly involve the Gram matrix $\Phib\Phib^\top$. Hence, even if the feature matrix $\Phib$ has full rank, its associated  Gram matrix $\Phib\Phib^\top$ may numerically not have full rank. This renders the solution $\Wsvd$ employing the singular-value decomposition of the feature matrix $\Phib$ more stable. All formulations have the same computational complexity $\O(ND_r^2+D_r^3)$. 

We remark that to mitigate eventual numerical instabilities caused by ill-conditioned data or feature matrices one can artificially add small noise to the training data~\cite{MaGo25}. The addition of small noise to an ill-conditioned matrix has been shown rigorously to produce a well-conditioned matrix
with high probability~\cite{SpielmanTeng04}. 

In the underparametrized regime with $N\gg D_r$ that is typically encountered in the case of forecasting dynamical systems of low to moderate dimension $D$ in principle no regularization is required and one can set $\beta=0$. In the first two formulations, however, non-zero regularization is required to control ill-conditioned feature matrices. As already realized for next-generation reservoir computers~\cite{DosSantosBollt25}, the singular-value decomposition of the feature matrix $\Phib$ allows for $\beta=0$, leading to an improved surrogate map that better matches the data.  


\subsection{Activation functions $\sigma$}
\label{sec:activation}

\begin{figure}[tbh]
    \centering
    \includegraphics[width=0.9\linewidth]{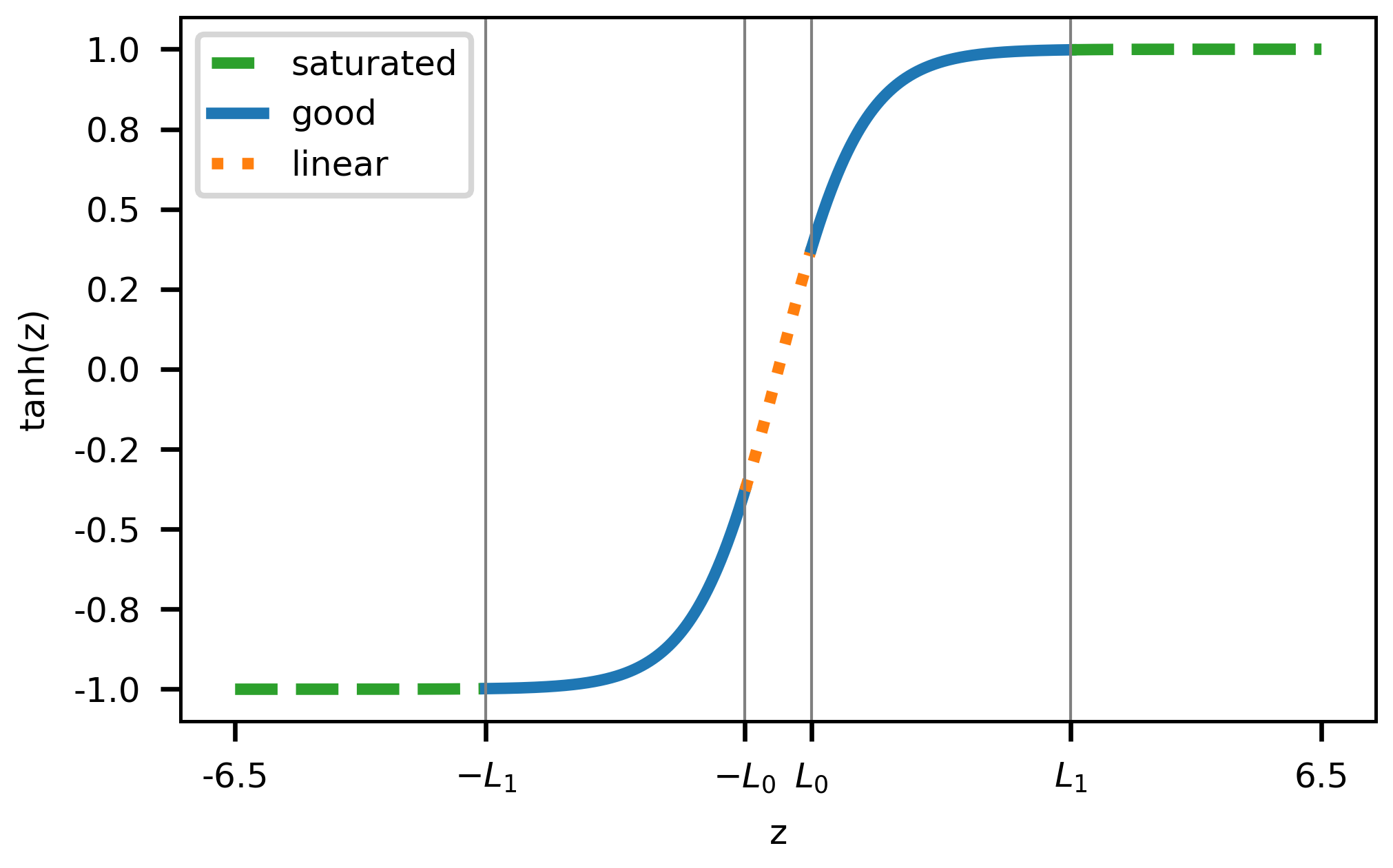}\\
    \includegraphics[width=0.9\linewidth]{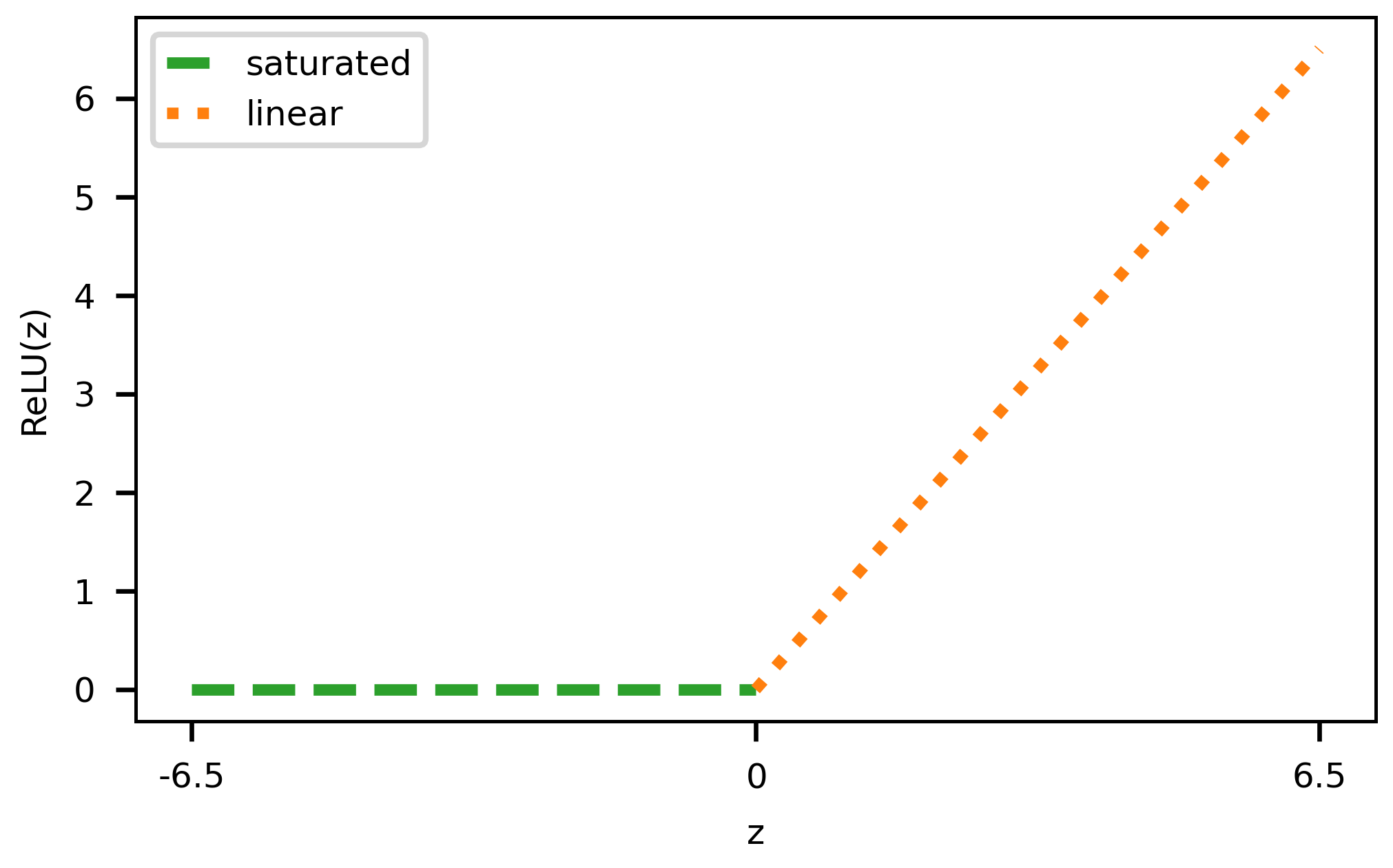}\\
    \includegraphics[width=0.9\linewidth]{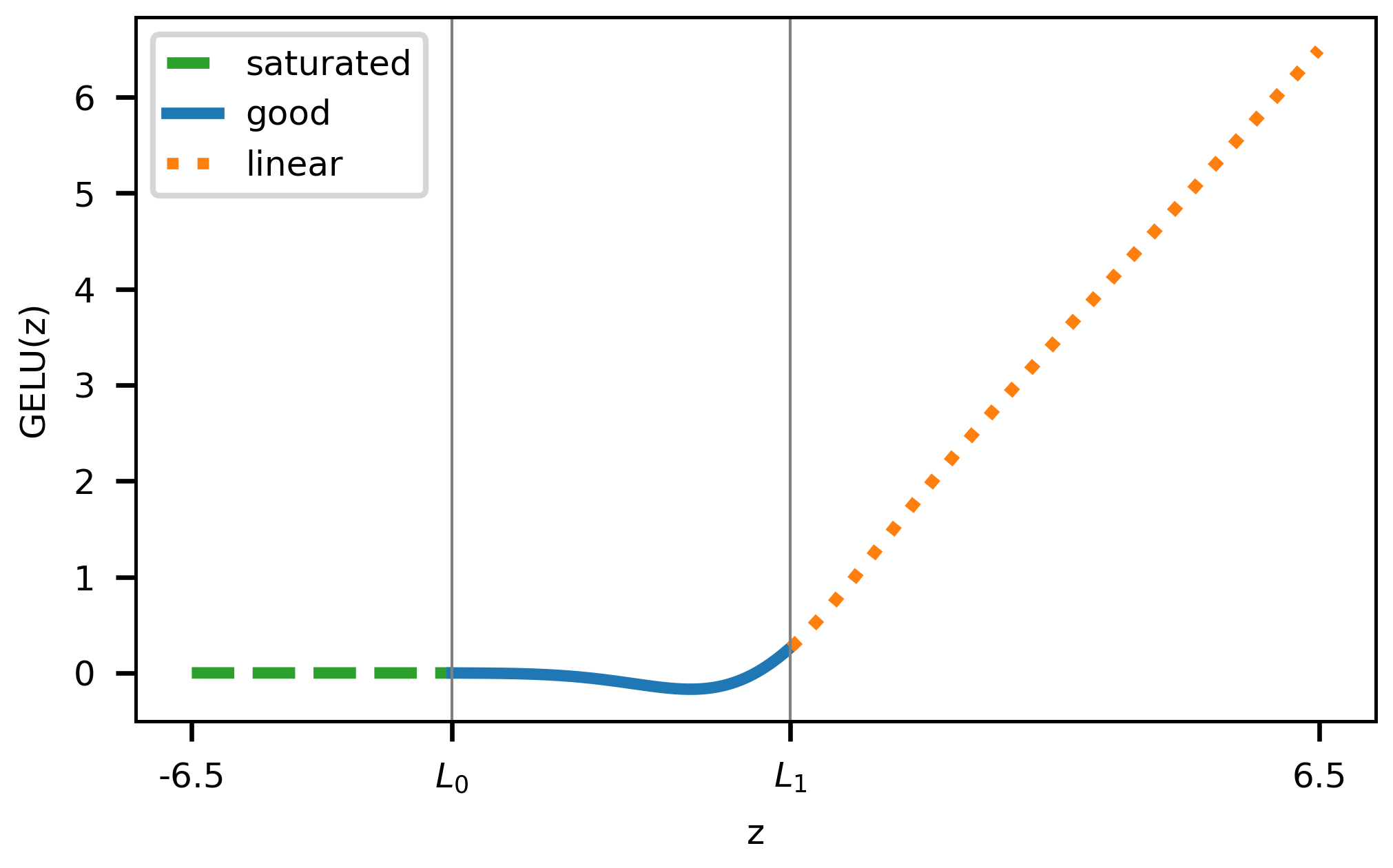}
    \caption{Activation functions $\sigma(x)$: the $\tanh$-function (top), the ReLU function (middle) and the GELU function (bottom). Vertical lines delineate where the domain of the activation function generates saturated or almost saturated, linear or almost linear, and strongly nonlinear features. The vertical lines are $(L_0,L_1)=(0.4,3.5)$ for $\sigma(x)=\tanh(x)$ and $(L_0,L_1)=(-3.5,0.4)$ for GELU. The ReLU activation function consists of only saturated and linear regions.}
    \label{fig:sigma}
\end{figure}

The activation function $\sigma$ needs to be sufficiently nonlinear. It is well-known that linear models are not capable of approximating nonlinear dynamical systems. We consider here three choices of the activation function. First, we employ the widely used hyperbolic $\tanh$-function with $\sigma(x)=\tanh(x)$. Second, the rectified linear unit (ReLU) with $\sigma(x)={\rm{ReLU}}(x)={\rm{max}}(x,0)$ which is widely used as an activation function in deep neural networks, and lastly a Gaussian Error Linear Unit (GELU) $\sigma(x) = {\tiny{\frac{x}{2}}}( 1+{\rm{erf}}(x/\sqrt{2}))$ which is widely used in large language models. The GELU function can be approximated by the hyperbolic $\tanh$-function as $\text{GELU}(x) \approx 0.5 x (1 + \tanh(\sqrt{2/\pi}(x + 0.044715 x^3)))$ which allows for a faster computation than the error function ${\rm{erf}}(x)$. We depict in Figure~\ref{fig:sigma} all three choices for the activation function. It is seen that the domains of the $\tanh$-function and the GELU-function can be roughly decomposed into three regions: an almost saturated, an almost linear and a strongly nonlinear region. In the saturated region the  surrogate map will generate the same output for different input data $\u$. This severely hampers the expressivity of RFMs, requiring significantly more features, i.e. larger values of $D_r$, to discern data. Similarly, linear and almost linear features come with an impeded expressivity. The remaining region of strongly nonlinear features will be labelled as {\em{good region}} with corresponding {\em{good}} features~\cite{MaGoNi26}. This will inform one of the sampling methods discussed in the next subsection~\ref{sec:hit_and_run}.

%


\subsection{Sampling internal weights $(\Win,\bin)$}
\label{sec:sampling}

In many applications the inner parameters of an RFM are independent random draws from a fixed distribution such as a uniform or a Gaussian distribution. Consider for example a uniform distribution
\begin{align} 
\label{eq:uniform}
\Win_{ij} \sim \mathcal{U}[-w, w], \qquad \bin_i \sim \mathcal{U}[-b, b],
\end{align}
for $i = 1, \ldots, D_r$ and $j = 1, \ldots, D$. The forecast skill of the associated learned RFM surrogate map crucially depends on the intervals specified by  $w\in \R_+$ and $b\in \R_+$. For example, for $\tanh$-activation function, if the intervals are too small, the features $\sigma\left(\Win\u_n + \bin\right)$ lie in the linear region of the activation function and the features are essentially linear. If $b$ is too large, the features lie in the saturated region and the features are close to $\pm 1$ regardless of the input. We describe two methods that aim at optimizing the expressivity of the features.


\subsection{Bayesian optimization: UBayes}
\label{sec:UBayes}

Rather than fixing the sizes of the intervals, one can treat $(w,b)$ and the regularization parameter $\beta$ as hyperparameters and optimise them directly for forecast skill rather than for the one-step training error~\eqref{eq:cost}. In particular, we will optimize for the expected valid prediction time~\eqref{eq:VPT}, defined below in Section~\ref{sec:model}, where we perform the average over $M=500$ independent realizations. We follow~\citet{LevineStuart22} and \citet{DunbarEtAl24} and employ a Bayesian strategy where the cost function is approximated by a Gaussian process. We optimize here over a uniform distribution~\eqref{eq:uniform} and  coin this sampling method uniform Bayesian sampling (UBayes). This can be implemented with the function \texttt{skopt} of the \texttt{scikit-optimize} python package. For each realisation of some $(w,b)$ we choose $D_r(D+1)$ internal weights and propagate the surrogate model forward in time to determine the associated forecast skill, i.e. the associated cost. This renders this sampling method computationally rather costly. 


\subsection{Hit-and-run sampling: H\&R}
\label{sec:hit_and_run}

Motivated by the observation, illustrated in Figure~\ref{fig:sigma}, that the domain of any activation function is comprised of several regions that map either into (almost) linear, into (almost) saturated or into good features, a computationally cheap sampling method was introduced~\cite{MaGoNi26,MaGo25} that draws internal weights $(\Win,\bin)$ conditional on all $N$ training data being mapped into the good range that is bounded by $L_0$ and $L_1$ (cf. Figure~\ref{fig:sigma}). For $\sigma(z) = \tanh(z)$, the lower bound $L_0$ controls the linear features and the upper bound $L_1$ controls the saturated features. Hence, to obtain good features, we select $(\mathbf{W}_{in}, \mathbf{b}_{in})$ such that
\begin{align}
 L_0 < |\Win \u_{n} + \bin| < L_1, \quad \forall~n = 0,1,\ldots,N.
\end{align}
Denote the $i$-th row of $\Win$ by $\w_i$ and the $i$-th entry of $\bin$ by $b_i$ for each $i = 1,2,\ldots,D_r$. A feature generated by $(\w_i, b_i)$ is called a {\em{good feature}} if 
\begin{align} 
 L_0 < |\w_i^\top \u_n + b_i| < L_1, \quad \forall~n = 0,1,\ldots,N.
\label{eq:f_good}
\end{align}
Similarly, a feature generated by $(\w_i, b_i)$ is called {\em{linear}} if
\begin{align} 
|\w_i^\top \u_n + b_i| \leq L_0, \quad \forall~n = 0,1,\ldots,N,
\label{eq:f_lin}
\end{align}
and a feature generated by $(\w_i, b_i)$ is called {\em{saturated}} if
\begin{align}    
|\w_i^\top \u_n + b_i| \geq L_1, \quad \forall~n = 0,1,\ldots,N.
\label{eq:f_sat}
\end{align}

The one-shot hit-and-run algorithm introduced by~\citet{MaGoNi26} samples conditionally from the good, linear and saturated features. This method has a significantly lower computational cost than the UBayes method described above in Section~\ref{sec:UBayes}. It was shown that when the outer weights are obtained from the formulation~\eqref{eq:Wtransp} with $\W=\Wtrans$ the presence of good features significantly improves the forecast skill and that the learned outer weights suppress saturated and (to a lesser degree) linear features. 

For later purpose we define $p_g$, $p_l$ and $p_s$ as the fractions of good, linear and saturated features, for given internal weights $(\Win,\bin)$, i.e. as the number of good, linear or saturated rows of the feature matrix $\mathbf{\Phi}$ normalized by the total number of rows $D_r$. The hit-and-run algorithm allows for the design of internal weights corresponding to any fraction $p_{g,l,s}$. For internal weights obtained from UBayes, however, it turns out that the sampled internal weights do not map all of the training data into a specified range. We can nevertheless quantify how many of the $N$ input data $\u_n$ are mapped into a specific region. We denote those fractions for each row $i=1,\ldots, D_r$ as $f_g(i)$, $f_l(i)$ and $f_s(i)$, respectively.  

It is pertinent to mention that the linear and saturated features as defined above are not fully linear or saturated but still are weakly nonlinear. To obtain truly linear features we require a linear model with a linear activation function $\sigma(x) = x$. Fully saturated features can be generated from a $\tanh$-activation function up to machine accuracy by choosing extremely large values of $L_0$ and $L_1$; we shall consider $L_0=10$ and $L_1=20$ below in Section~\ref{sec:numerics} to generate fully saturated features.   


\section{Model}
\label{sec:model}
We consider the $D=3$-dimensional Lorenz system~\cite{Lorenz63} (L63) with the classical parameters
\begin{align}
    \begin{aligned}
    \frac{dx}{dt} &= 10 (y - x), \\
    \frac{dy}{dt} &= x (28 - z) - y, \\
    \frac{dz}{dt} &= x y - \frac{8}{3} z,
    \end{aligned}\label{eq:L63}
\end{align} 
and consider equally spaced noise-free observations $\u_n = \u(t_n)$ for $t_n = n \Delta t$ with $\Delta t=0.01$ for a fully observed state $\u=(x,y,z)^\top$.

We employ the valid prediction time (VPT) of a surrogate model, measured in Lyapunov times, 
\begin{align}
    {\rm VPT} = \frac{1}{T_{\lambda}} \underset{n}{\sup} \left\{ n \Delta t : \sqrt{\frac{1}{D}\sum_{i=1}^D\left( \frac{\hat{\u}_{n,i} - \u_{n,i}}{\sigma_i} \right)^2} < \varepsilon \right\},
\label{eq:VPT}    
\end{align}
where $T_{\lambda}=1/\lambda$ is the Lyapunov time with $\lambda$ being the maximal Lyapunov exponent.  The Lorenz system~\eqref{eq:L63} has a maximal Lyapunov exponent of $\lambda = 0.91$~\cite{platt2022systematic}. The error between the output of the surrogate model $\hat\u$ and a test reference trajectory $\u$ is normalized componentwise by the standard deviation ${\bm{\sigma}}\in\mathbb{R}^3$. The standard deviation is numerically estimated from the training data. In the following we employ a threshold parameter $\varepsilon=0.3$. VPT has been widely used as a benchmark diagnostic~\cite{PathakEtAl18,vlachas2020backpropagation,MaGo25}. In particular, we will report on the mean valid prediction time $\E[{\rm{VPT}}]$ obtained as an average over $5,000$ realizations where we randomly draw the training data, test data and the internal weights. 


\section{Numerical results}
\label{sec:numerics}

We now conduct a numerical exploration of the three questions posed in the Introduction, which we reword here as
\begin{enumerate}[label=(\textit{\roman*})]
 \item What numerical method should be used to solve the least-square regression problem
 \item How to best sample the internal weights
 \item What activation function should be used?
\end{enumerate}


\subsection{Choice of numerical method to obtain the outer weights}
\label{sec:nummeth}

We begin with the numerical investigation of how each of the three formulations of the least-square problem~\eqref{eq:lsq} perform, namely $\Winv$ obtained by explicitly performing the inverse, $\Wtrans$ obtained by solving the linear system~\eqref{eq:Wtransp} and $\Wsvd$ obtained by exploiting a singular-value decomposition of $\Phib$ given by~\eqref{eq:Wsvd}. All three formulations are mathematically equivalent but perform differently when numerically implemented. We consider here a $\tanh$-activation function and focus first on the well underparametrized case with $N\gg DD_r$. In this case, regularization should mathematically not be required since a unique solution of the least-square problem~\eqref{eq:cost} exists for $\beta=0$. We draw the internal weights $(\Win,\bin)$ by employing the hit-and-run algorithm (H\&R) sampling from only good features with $p_g=1$  (i.e. from the blue range in Figure~\ref{fig:sigma} for the $\tanh$-function). 

\begin{figure*}[!htp]
    \centering
    \includegraphics[width=0.8\linewidth]{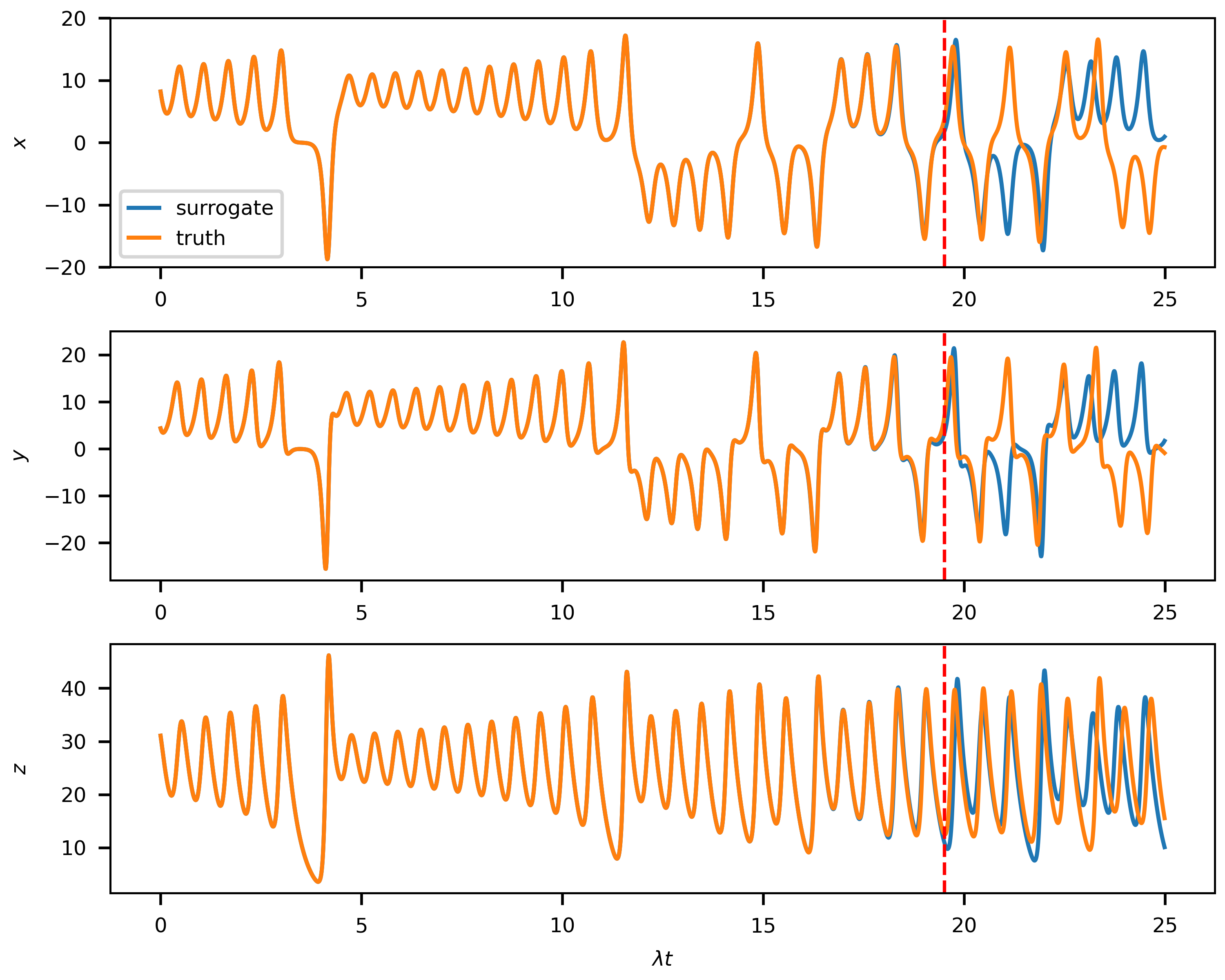}
    \caption{An example of a forecast by an RFM model with width $D_r=128$ for the L63 system~\eqref{eq:L63}. The surrogate model is able to forecast accurately up to ${\rm{VPT}}\approx 19.5$ Lyapunov time units.}
    \label{fig:L63_snapshot}
\end{figure*}

Figure~\ref{fig:L63_snapshot} shows a single trajectory of the L63-system~\eqref{eq:L63} together with the autoregressively run RFM surrogate map initialized with the same initial condition of a reference trajectory when $\Wsvd$ is used with $\beta=0$. For this particular choice of internal weights and training data the surrogate map tracks the reference trajectory until a time of ${\rm{VPT}}\approx 19.5$ Lyapunov times. Surrogate maps leading to similarly remarkable forecast times can be generated also by $\Wtrans$; however, $\Winv$ fails to produce good forecasts and generates surrogate maps that are numerically unstable when run autoregressively, often settling on periodic orbits with state variables assuming values of several thousands; see also ~\citet{DosSantosBollt25} for similar observations in the context of next generation reservoir computers. 

\begin{figure}[tbh]
    \centering
    \includegraphics[width=0.8\linewidth]{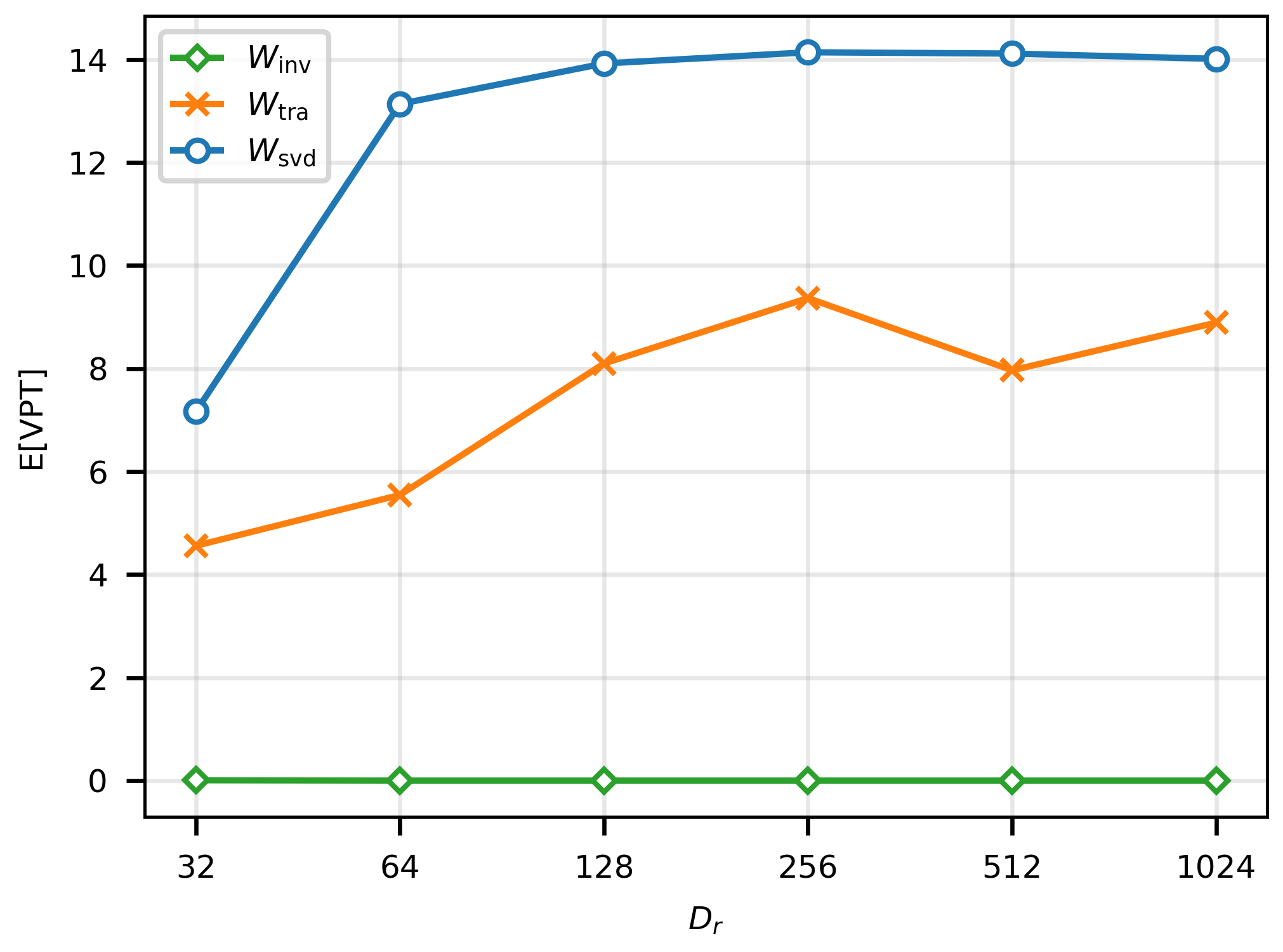} 
    \includegraphics[width=0.8\linewidth]{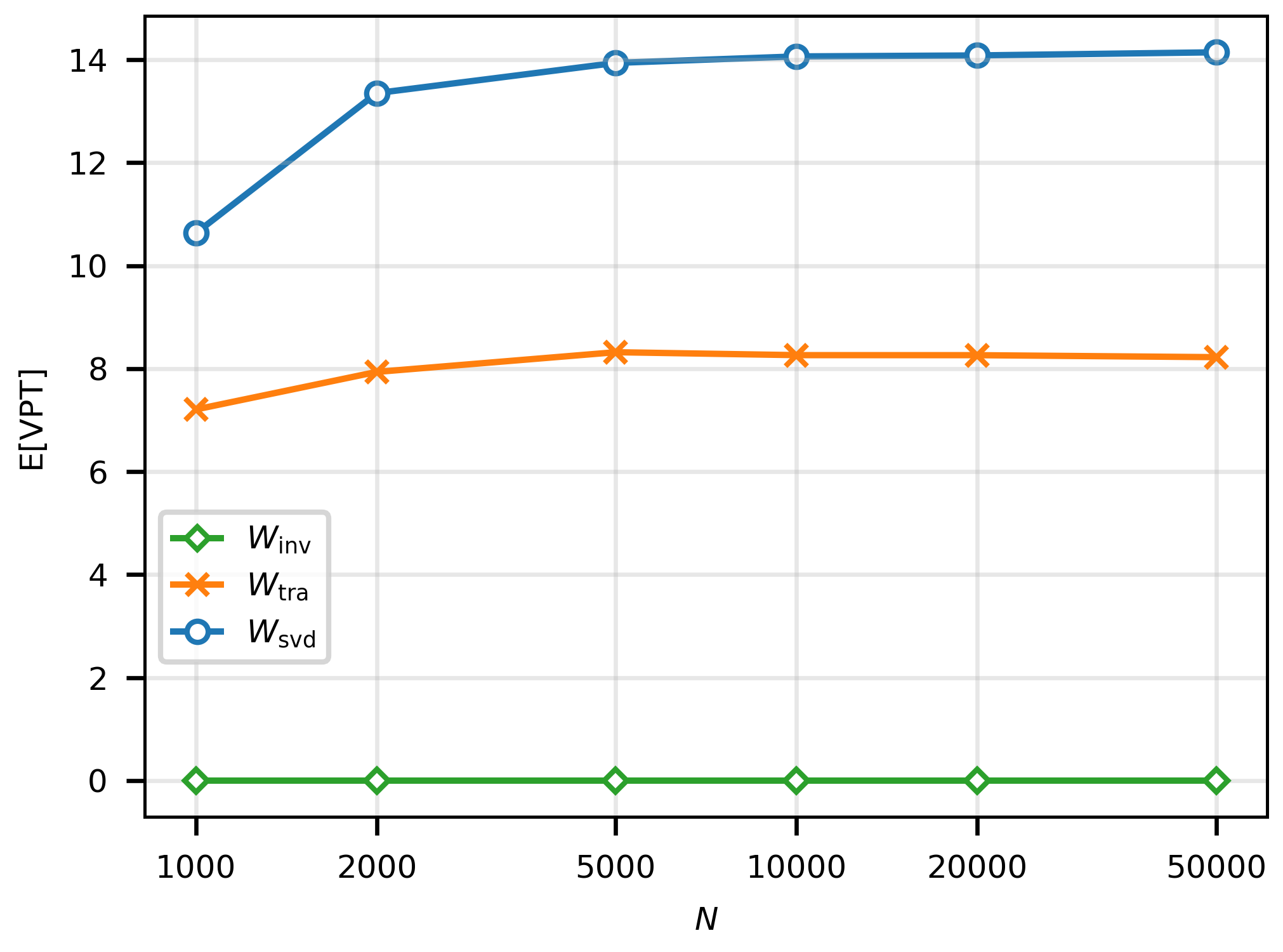}
    \caption{Mean valid prediction time $\E[{\rm{VPT}}]$ as a function of the feature dimension $D_r$ for fixed training data length $N=50,000$ (top) and as a function of the   training data length $N$ for fixed feature dimension $D_r=256$ for the three formulations of the least-square solution $\W$ with regularization hyperparameter $\beta = 0$.}    
    \label{fig:EVPT_HR}
\end{figure}

Figure~\ref{fig:EVPT_HR} provides a statistically more meaningful picture and shows the expected value of ${\rm{VPT}}$ as a function of the feature dimension $D_r$ (top) and of the number $N$ of training data used (bottom), averaged over $5,000$ randomized draws of the internal weights and the training data. Again we set the regularization parameter to zero. It is clearly seen that $\Wsvd$ significantly outperforms the other two methods. Note that $\E[\rm{VPT}]\approx 14$, achieved by using $\Wsvd$, constitutes a significant improvement over the previous record of $\E[\rm{VPT}]\approx 12$ for a deep version of RFM using $\Wtrans$~\cite{MaGo25}.

\begin{figure}[tbh]
    \centering
    \includegraphics[width=0.9\linewidth]{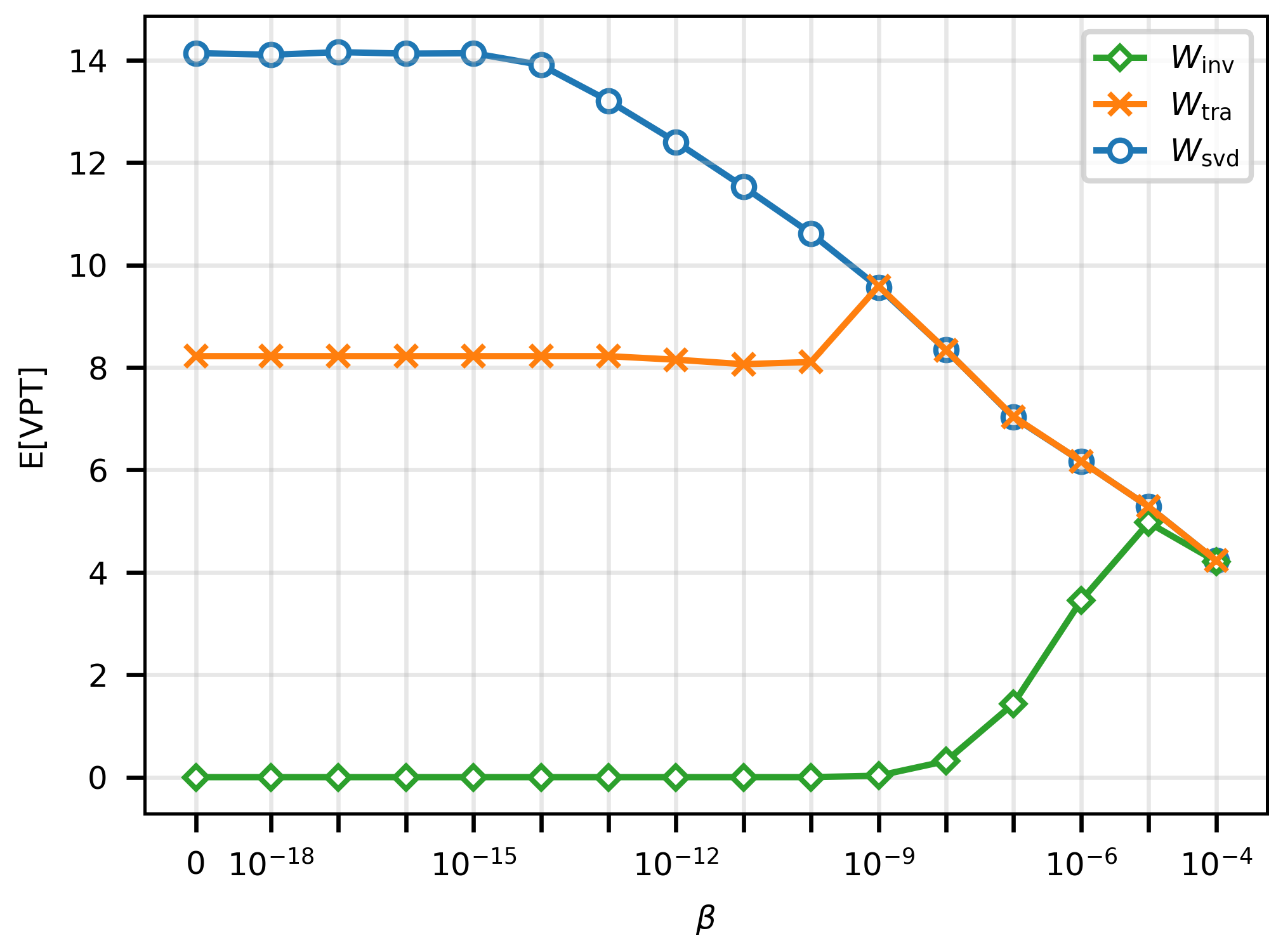}
    \caption{Mean valid prediction time $\E[{\rm{VPT}}]$ as a function of the regularization hyperparameter $\beta$ for the three formulations of the least-square solution $\W$. Parameters are $D_r = 256$ and $N = 50,000$.}
    \label{fig:beta_sweep}
\end{figure}

\begin{figure}[tbh]
    \centering
    \includegraphics[width=0.9\linewidth]{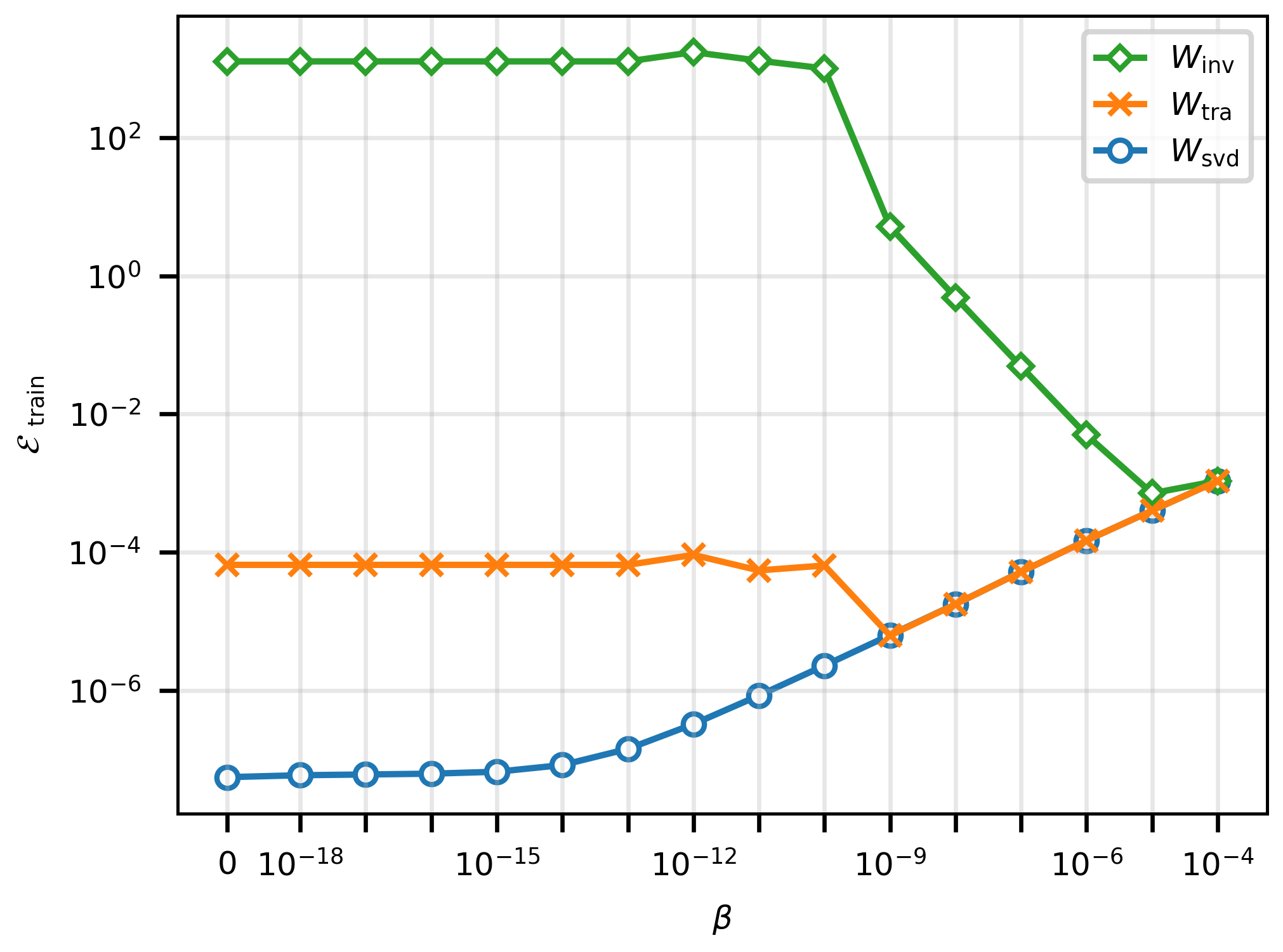}
    \caption{Data-mismatch error $\mathcal{E}_{\rm{train}}$~\eqref{eq:datamismatch} as a function of the regularization hyperparameter $\beta$ for the three formulations of the least-square solution $\W$. Parameters are $D_r = 256$ and $N = 50,000$.}   
    \label{fig:Etrain}
\end{figure}

The different performance of the three formulations suggests that when using $\Winv$ and $\Wtrans$ additional non-zero regularization is required. For $D_r=256$ and $N=50,000$ the condition numbers are $\kappa(\Phib)\approx 10^{16}$ and $\kappa(\Phib\Phib^\top) = \kappa^2(\Phib)\approx 10^{32}\gg 1/\epsilon_m$, where $\epsilon_m\approx 2.2 \times 10^{-16}$ denotes machine accuracy. Indeed, as shown in Figure~\ref{fig:beta_sweep}, sufficient regularization stabilizes the surrogate map obtained from $\Winv$ achieving $\E[\rm{VPT}]\approx 5$. The value of $10^{-9} \lessapprox \beta\lessapprox 10^{-8}$, for which $\E[\rm{VPT}]$ for $\Wtrans$ coincides with the results obtained from $\Wsvd$, is of the same magnitude of the regularization parameter required for $\kappa(\Phib\Phib^\top+\beta \I)<1/\epsilon_m$ (not shown). We remark that the condition numbers of all three outer weight matrices $\Winv$, $\Wtrans$ and $\Wsvd$ are well below $30$ even for $\beta=0$. Figure~\ref{fig:beta_sweep} clearly shows that $\Wsvd$ performs best and that it does not require any regularization to achieve this. The behaviour of the forecast skill of the three different autoregressively run surrogate maps is mirrored in the accuracy of the one-step map as measured by the data mismatch training error 
\begin{align}
\mathcal{E}_{\rm{train}} = \frac{1}{N}\sum_{n=1}^N \|\W \Phib(\u_n) -\u_{n+1} \|.
\label{eq:datamismatch}
\end{align}
Figure~\ref{fig:Etrain} shows the training error $\mathcal{E}_{\rm{train}}$ as a function of the regularization parameter. For sufficiently large regularization $\beta$ all three methods coincide. This suggests that indeed the discrepancy of the three methods is due to their different numerical stability and that all three solve the same optimization problem~\eqref{eq:cost}. 

\begin{figure}[tbh]
    \centering
    \includegraphics[width=0.8\linewidth]{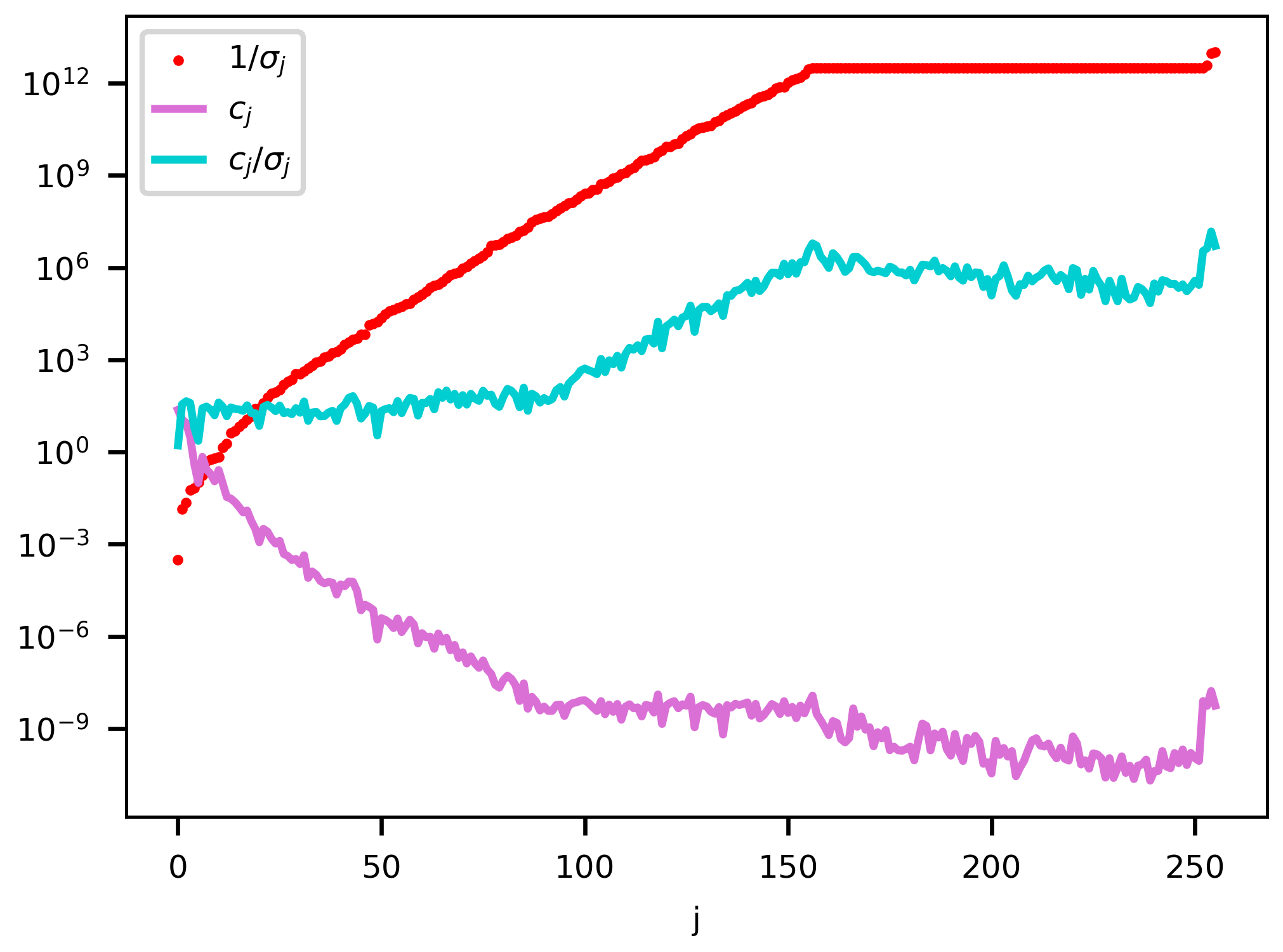}
    \caption{Inverse of the singular values $\sigma_j$ of $\Phib$, the projections $c_j$ of the associated right singular vectors onto the data and the norm $\|\a_j\|=c_j/\sigma_j$. Parameters are $D_r = 256$ and $N = 50,000$.}
    \label{fig:no_blow_up}
\end{figure}

To better understand the cause for the different numerical performance of the three different surrogate models and why the singular value decomposition works so well despite the small singular values of $\mathcal{O}(10^{-12})$, we rewrite~\eqref{eq:Wsvd} as
\begin{align}
\Wsvd(\beta) = \sum_{j=1}^{D_r} \frac{\sigma_j}{\sigma_j^2+\beta} \Y \v_j \u_j^\top,
\end{align}
which illustrates the well-known result that regularization suppresses directions in the data associated with the smallest singular values with $\sigma^2_j \ll \beta$. To focus on eventual numerical instability of $\Wsvd$ we consider $\beta=0$ and write
\begin{align}
\Wsvd(0) = \sum_{j=1}^{D_r} \a_j \u_j^\top,
\end{align}
with $\a_j = \Y\v_j/\sigma_j$. The quantity
\begin{align}
c_j = \|\Y \v_j\|
\label{eq:cj}
\end{align}
quantifies how much the data $\Y$ project onto each right singular vector, and contributes to the norm 
\begin{align}
\|\a_j\|= \frac{c_j}{\sigma_j},
\label{eq:kj}
\end{align}
which quantifies the contribution of each singular direction to the unregularized regression solution. Figure~\ref{fig:no_blow_up} shows that the singular values become very small, leading to an increase of $1/\sigma_j$ to $\mathcal{O}(10^{12})$. However, the coefficients $c_j$ also decrease rapidly, indicating that the projections of the data matrix $\Y$ onto the right singular vectors associated with the smallest singular vectors are very small and hence these directions are not expressed in the data. This, in turn, as Figure~\ref{fig:no_blow_up} shows, does not imply that the directions associated with the smallest singular values are negligible, since $\|\a_j\|$ is of the order $\mathcal{O}(10^6)$--$\mathcal{O}(10^7)$, indicating that they contribute to the outer weight matrix norm. The application of a non-zero regularization would lead to a suppression of these directions with the consequence of  substantially altering the learned surrogate map; for $\beta>10^{-15}$ already the forecast skill $\E[{\rm{VPT}}]$ begins to decrease; cf. Figure~\ref{fig:beta_sweep}. As discussed above, for the solutions $\Winv$ and $\Wtrans$, regularization stabilizes the surrogate map but introduces approximation bias that degrades their respective forecast skills.

\begin{figure}[tbh]
    \centering
    \includegraphics[width=0.9\linewidth]{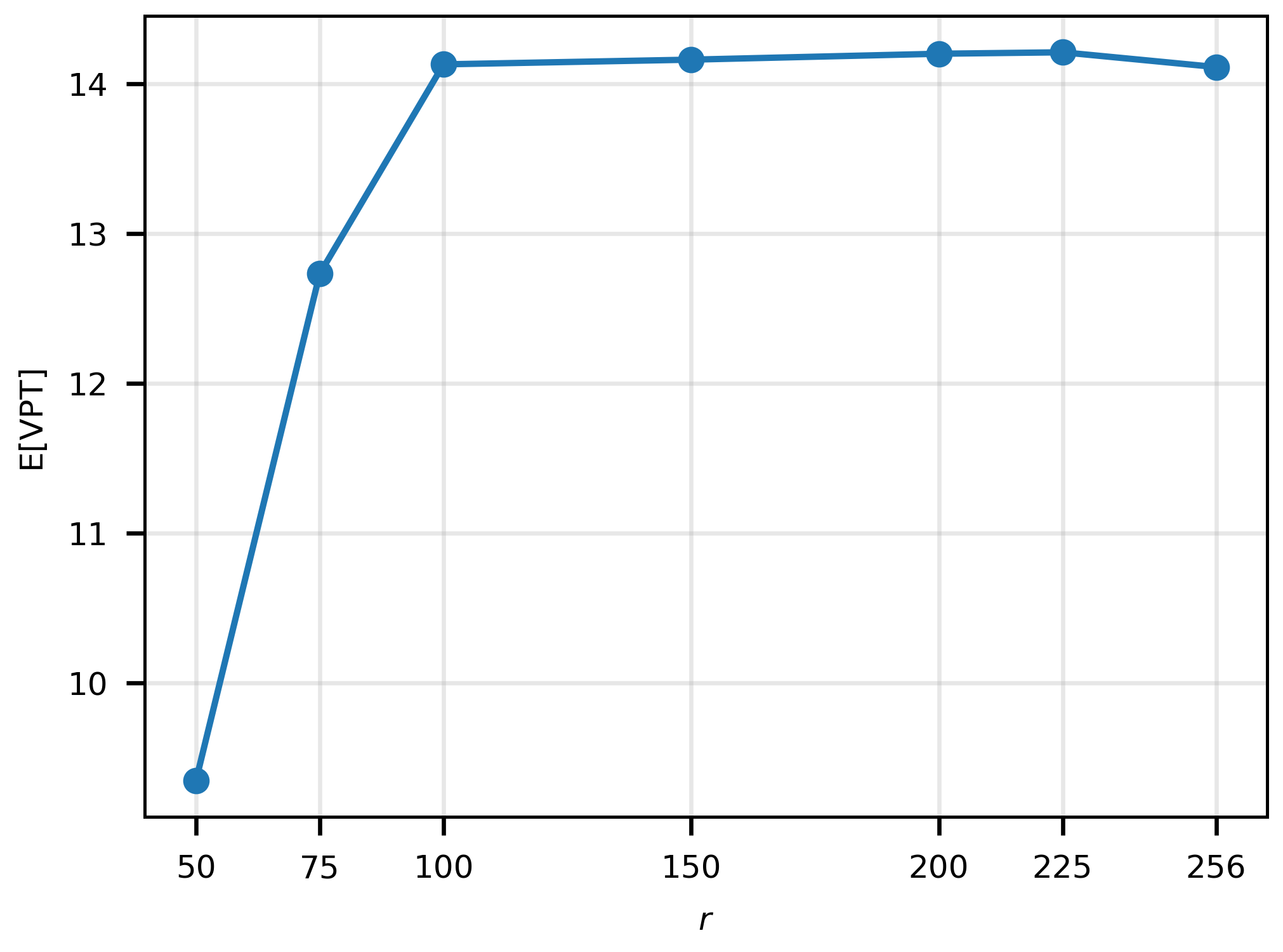}
    \caption{Mean valid prediction time $\E[{\rm{VPT}}]$ as a function of the truncation parameter $r$ for an outer weight matrix $\Wsvd^{(r)}(0)$. Parameters are $D_r = 256$ and $N = 50,000$ and $\beta=0$.}
    \label{fig:svdred}
\end{figure}

The rapid decay of the projections $c_j$ of the directions $\v_j$ onto the data, as shown in Figure~\ref{fig:no_blow_up}, suggests that the directions associated with the smallest singular values do not carry any information about the dynamics. This is confirmed in Figure~\ref{fig:svdred} where we show the forecast skill $\E[{\rm{VPT}}]$ obtained from a truncated outer weight solution
\begin{align}
\Wsvd^{(r)}(0) = \sum_{j=1}^{r} \a_j \u_j^\top,
\end{align}
for $r\in[100,D_r]$. It is seen that for $D_r\ge 100$ the forecast skill does not improve, so despite their non-negligible weights, quantified by $\|\a_j\|$, directions associated with the smallest singular values do not carry dynamical information that is significant for the surrogate map.  

%


\subsection{Choice of sampling method for internal weights}
\label{sec:sample}

\begin{figure}[tbh]
    \centering
    \includegraphics[width=0.8\linewidth]{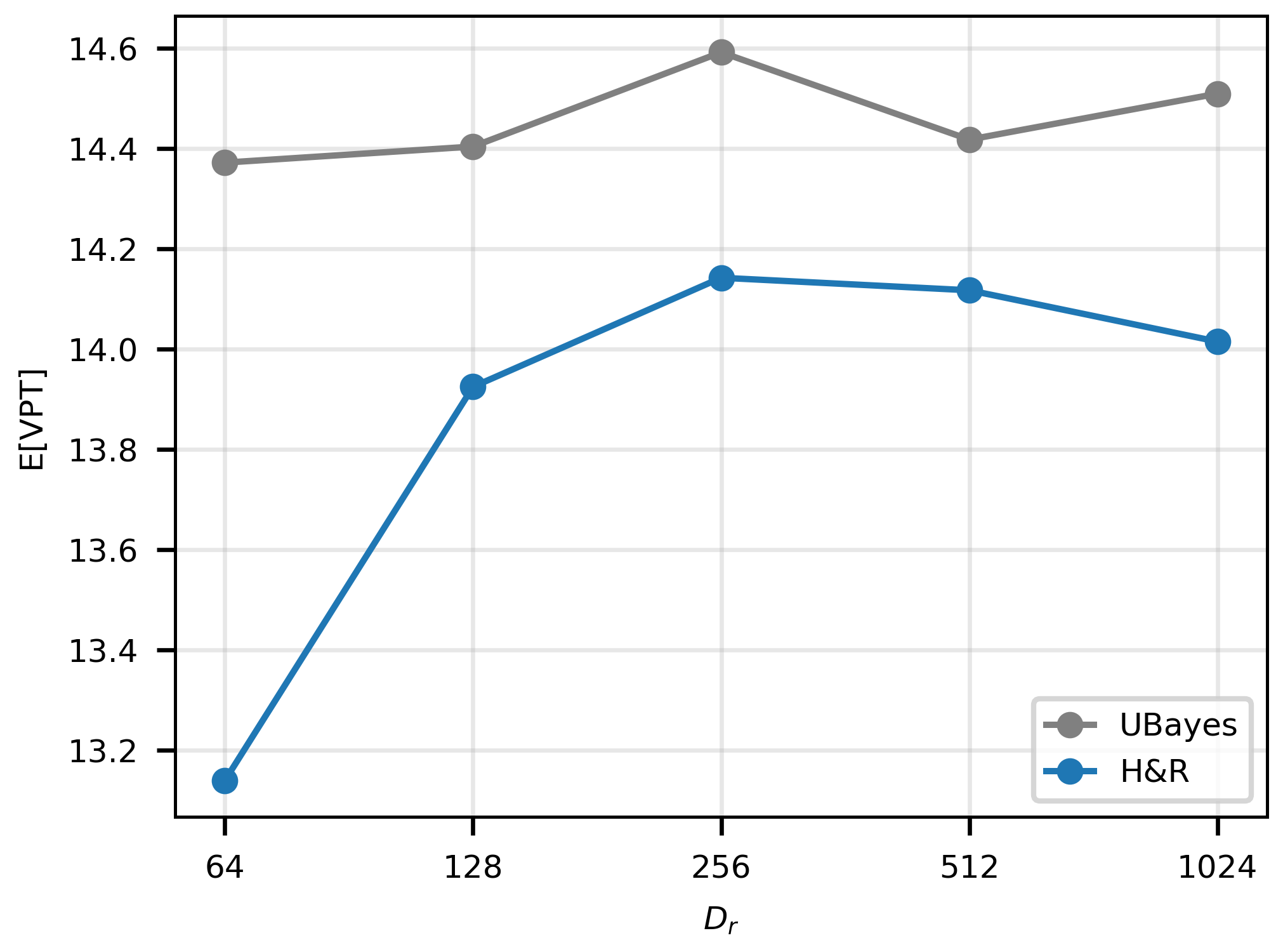}
    \caption{Mean valid prediction time $\E[{\rm{VPT}}]$ as a function of $D_r$ for internal weights $(\Win,\bin)$ sampled using UBayes and H\&R. Parameters are $N = 50,000$. $\Wsvd$ is employed with $\beta = 0$.}
    \label{fig:compare_sampling_methods}
\end{figure}

We now investigate how the two methods H\&R and UBayes used to sample the internal weights $(\Win,\bin)$ affect the forecast skill. Motivated by our results above, we use in the following $\Wsvd$ with $\beta=0$. We recall that UBayes performs a Bayesian optimization of the range of a uniform distribution~\eqref{eq:uniform} with the expected ${\rm{VPT}}$ as a cost function to be maximized. H\&R instead does not optimize but draws the internal weights such they map the data into the domain of the respective activation function where it is most nonlinear (cf. Figure~\ref{fig:sigma}).  Figure~\ref{fig:compare_sampling_methods} shows the mean VPT as a function of the feature dimension $D_r$. It is clearly seen that UBayes outperforms H\&R, in particular for smaller values of the feature dimension $D_r$. 

\begin{figure}[tbh]
    \centering
    \includegraphics[width=0.9\linewidth]{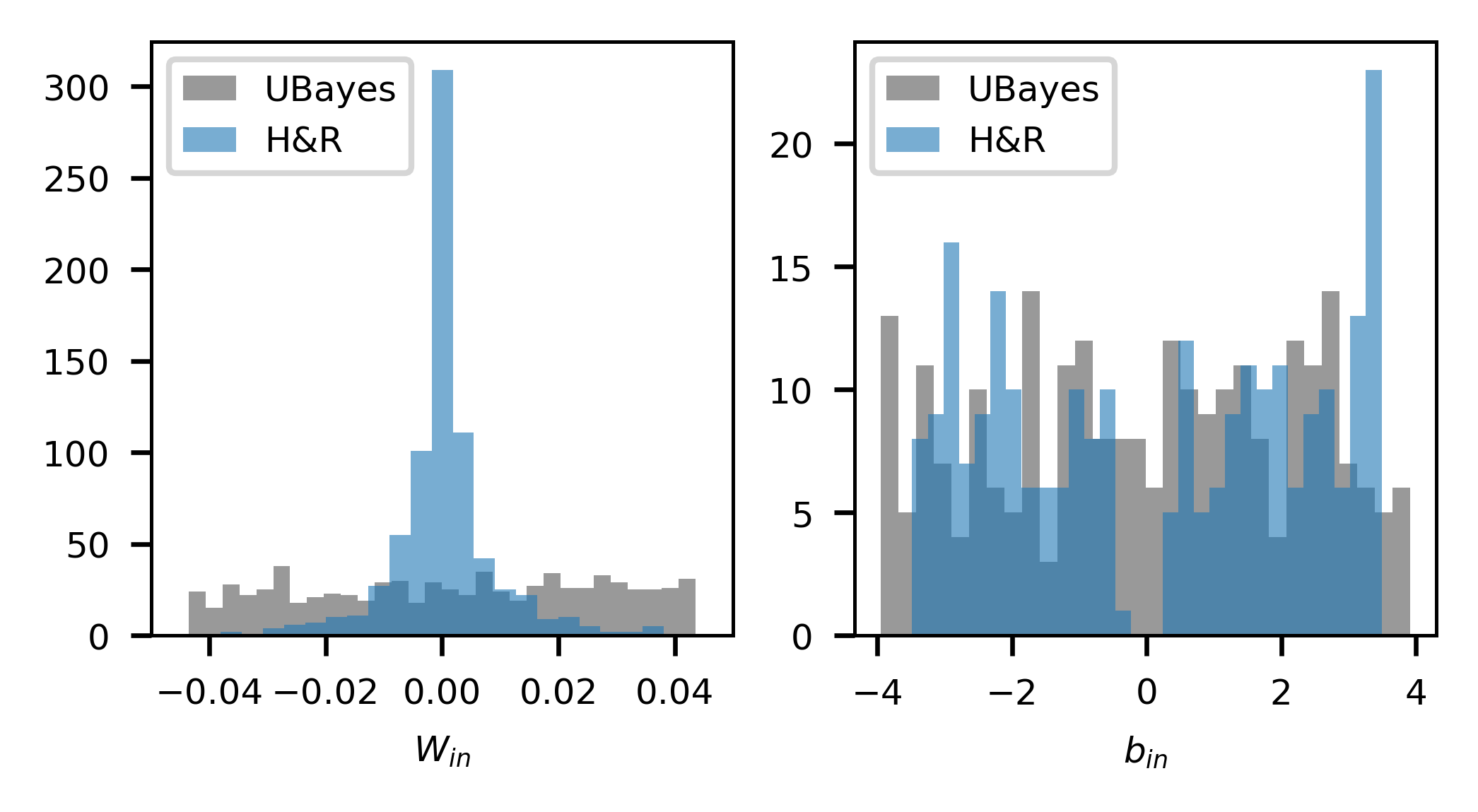}
    \caption{Distribution of internal weights and biases $(\Win,\bin)$  for UBayes and H\&R. Parameters are $D_r = 256$ and $N = 50,000$. $\Wsvd$ is employed with $\beta = 0$.}
    \label{fig:weight_hist}
\end{figure}

\begin{figure}[tbh]
    \centering
    \includegraphics[width=0.8\linewidth]{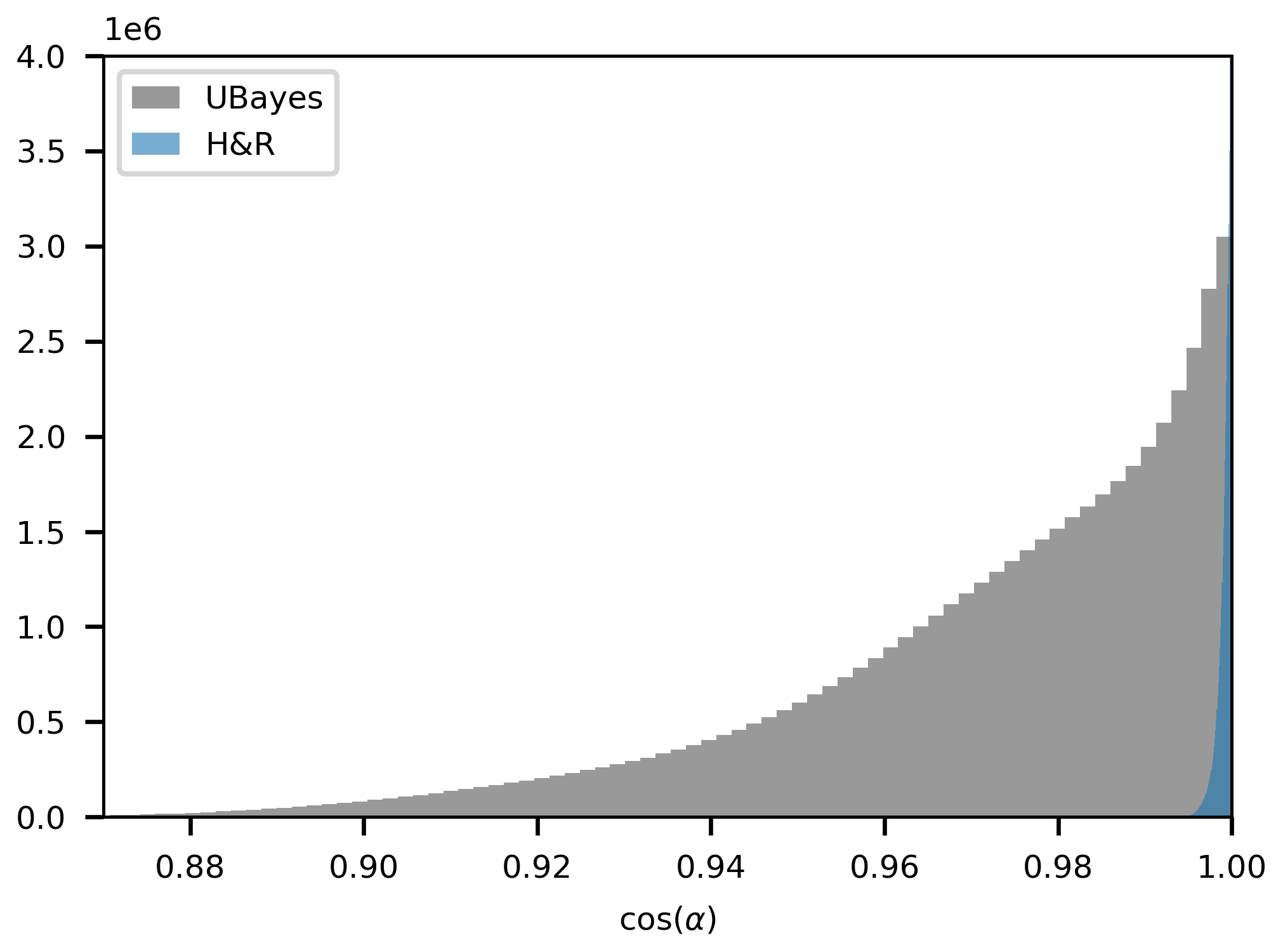}
    \caption{Empirical histogram of pairwise cosine similarities of the features for H\&R and UBayes. Parameters are $D_r = 256$ and $N = 50,000$. $\Wsvd$ is employed with $\beta = 0$.}
    \label{fig:cos_sim}
\end{figure}

\begin{figure}[tbh]
    \centering
    \includegraphics[width=0.8\linewidth]{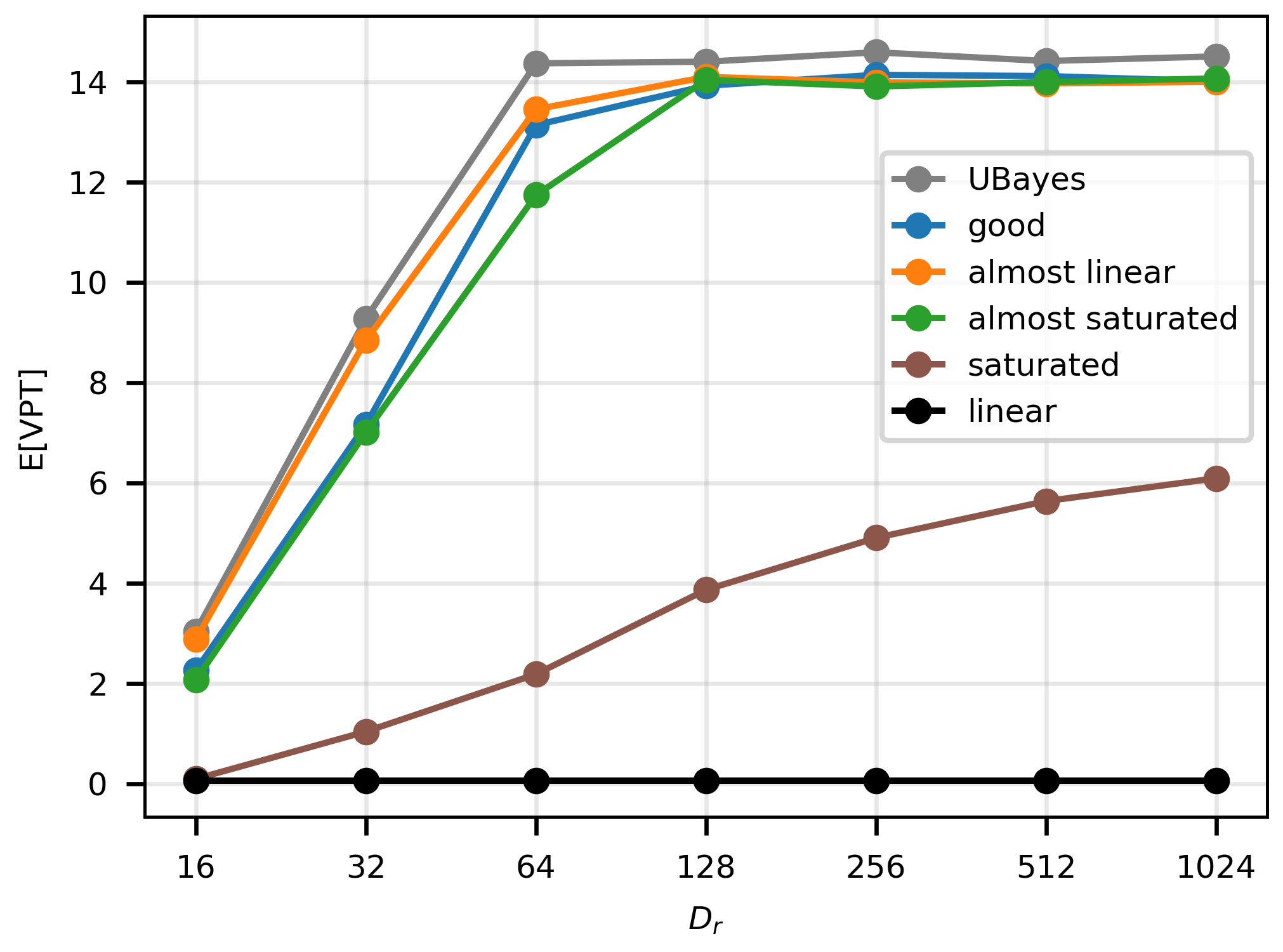}\\
    \includegraphics[width=0.8\linewidth]{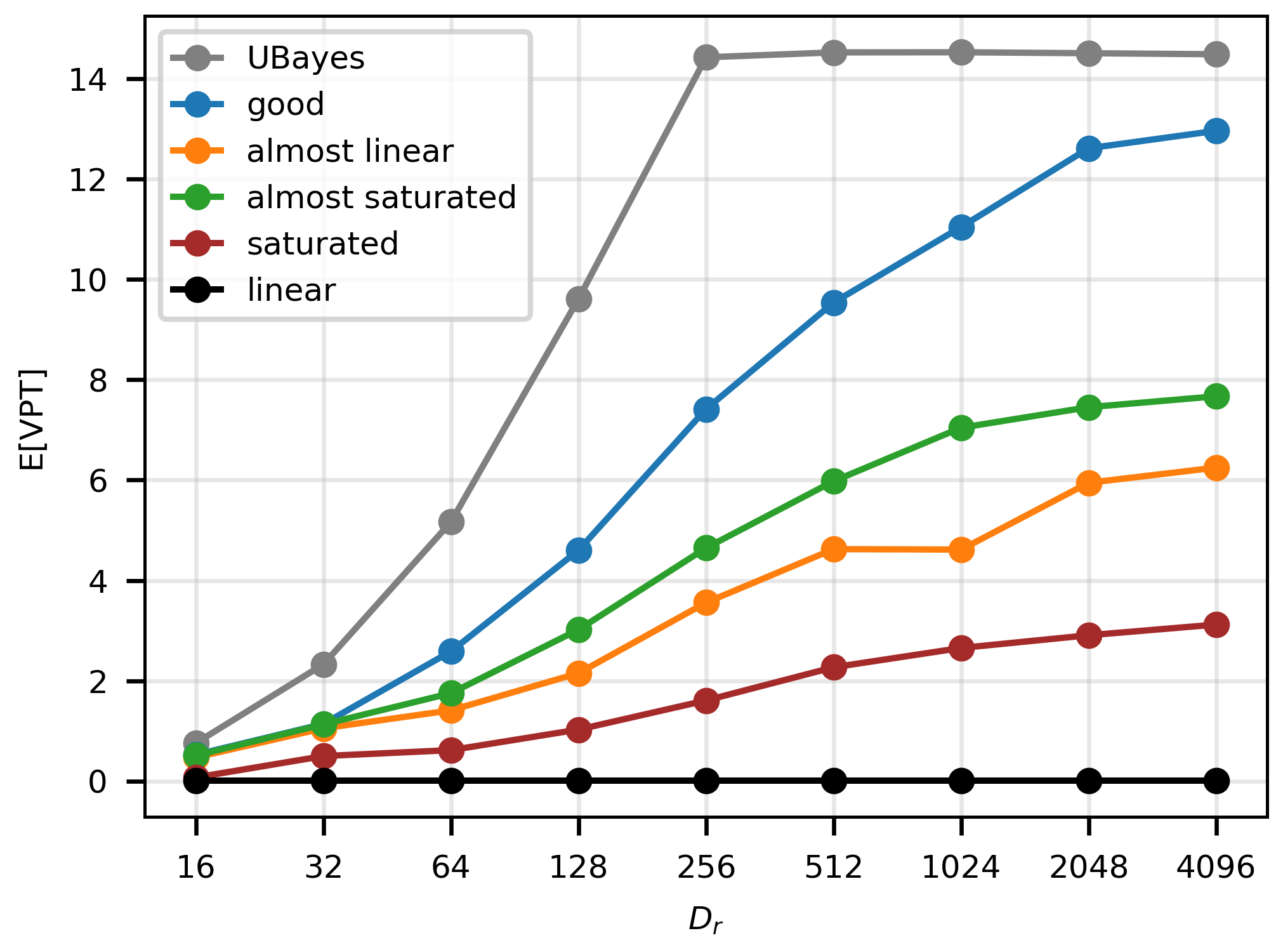}
    \caption{Mean valid prediction time $\E[{\rm{VPT}}]$ as a function of $D_r$ for different choices of sampling internal weights $(\Win,\bin)$. Parameters are $N = 50,000$. $\Wsvd$ is employed with $\beta = 0$. Top: $\Delta t=0.01$. Bottom: $\Delta t=0.1$.}
    \label{fig:compare_sampling_methods_features}
\end{figure}

This improved performance of UBayes compared to H\&R can be partially explained by the increased variance of the internal weights compared to a very narrow distribution for H\&R as seen in Figure~\ref{fig:weight_hist}. In fact, by design, the single-shot H\&R algorithm excludes biases with $\bin<L_0$ and $\bin>L_1$ which biases towards smaller weights. We remark that the computationally more costly standard hit-and-run algorithm~\cite{MaGoNi26} only slightly increases the variance of the weights. The reduced variance of the weights sampled using H\&R implies that the associated features exhibit less diversity. We quantify the feature diversity by the distribution of the pairwise cosine similarities of the columns of the feature matrix $\Phib$,
\begin{align}
 \cos\alpha = \dfrac{\varphib_n ^\top \varphib_m}{\|\varphib_n\| \|\varphib_m\|},
\label{eq:cosine_similarity}
\end{align}
where $\varphib_n$ is the $n$th column of the feature matrix $\Phib$ with $n=1,\ldots,N$. Figure~\ref{fig:cos_sim} clearly shows the very narrow distribution of the features sampled from H\&R around $\cos(\alpha)=1$, indicative of strongly aligned features. This seems to suggest that against the insights gained in previous work~\cite{MaGoNi26,MaGo25} the presence of good features is not required for designing good surrogate maps, or at least that there is a trade-off between having good features (at least for most of the data) and the diversity of the features. To further see in how far the nature of the features impacts on the forecast skill we show in Figure~\ref{fig:compare_sampling_methods_features} how $\E[{\rm{VPT}}]$ varies as a function of the feature dimension $D_r$ for ({\em{i}}) linear features obtained from a linear model with $\sigma(x)={\rm{id}}(x)$, ({\em{ii}}) almost linear features obtained from H\&R for a $\tanh$-activation function with $L_0=0$ and $L_1=0.4$, ({\rm{iii}}) saturated features obtained from H\&R for a $\tanh$-activation function with $L_0=10$ and $L_1=20$, ({\rm{iv}}) almost saturated features obtained from H\&R for a $\tanh$-activation function with $L_0=3.5$ and $L_1=6.5$, and ({\rm{v}}) good features obtained from H\&R. Figure~\ref{fig:compare_sampling_methods_features} shows $\E[{\rm{VPT}}]$ as a function of $D_r$ for two sampling times $\Delta t$. Shown are results for $\Delta t=0.01$ for which the surrogate map is near-identity and for a larger sampling time with $\Delta t = 0.1$ for which the surrogate map is fully nonlinear.  

It is seen that purely linear features do not allow for any meaningful forecast skill in both cases. Purely saturated features $\Phi_{ij} \in \{\pm 1\}$, allow for $\E[{\rm{VPT}}]>0$, increasing with the feature dimension, but only achieve $\E[{\rm{VPT}}]\approx 6$ at $D_r=1024$ for $\Delta t = 0.01$ whereas all other methods (except the linear model) achieve $\E[{\rm{VPT}}]\approx 14$. Remarkably even a small amount of nonlinearity is sufficient to lead to a sufficiently expressive feature matrix leading to near-optimal forecast skill for $D_r\ge 128$ for almost linear and almost saturated features.

For the small sampling time $\Delta t =0.01$ the almost linear functions perform almost as well as UBayes for small feature dimension $D_r$, outperforming good features. This can be understood by realizing that for small sampling times, the flow map is near-identity and hence RFMs need to learn the identity map which can be well approximated using almost linear functions. Conversely, for a large sampling time $\Delta t = 0.1$ the surrogate map is highly nonlinear and almost linear features are less well suited and perform worse than the better adapted nonlinear good features. 

\begin{figure}[tbh]
    \centering
    \includegraphics[width=0.8\linewidth]{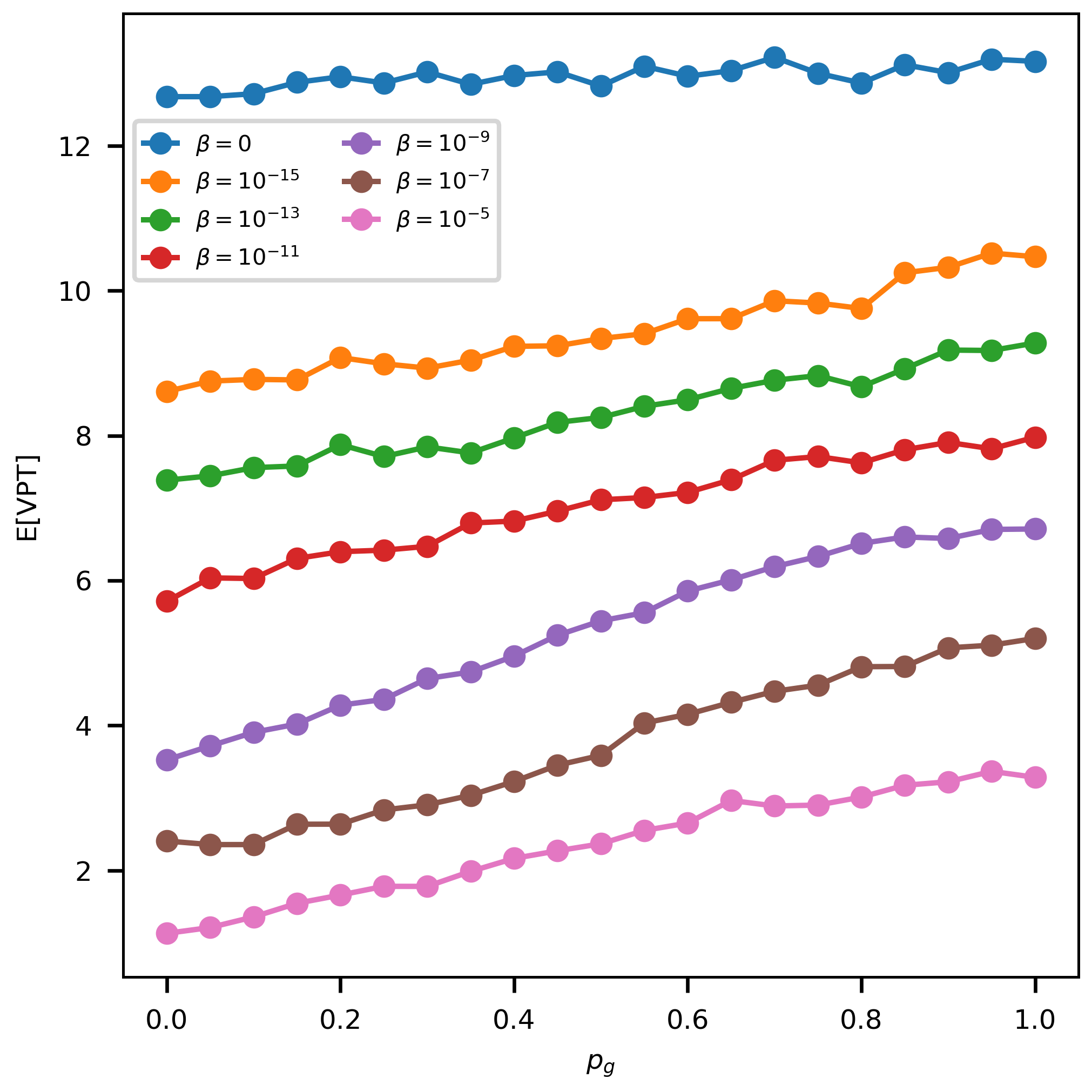}
    \includegraphics[width=0.8\linewidth]{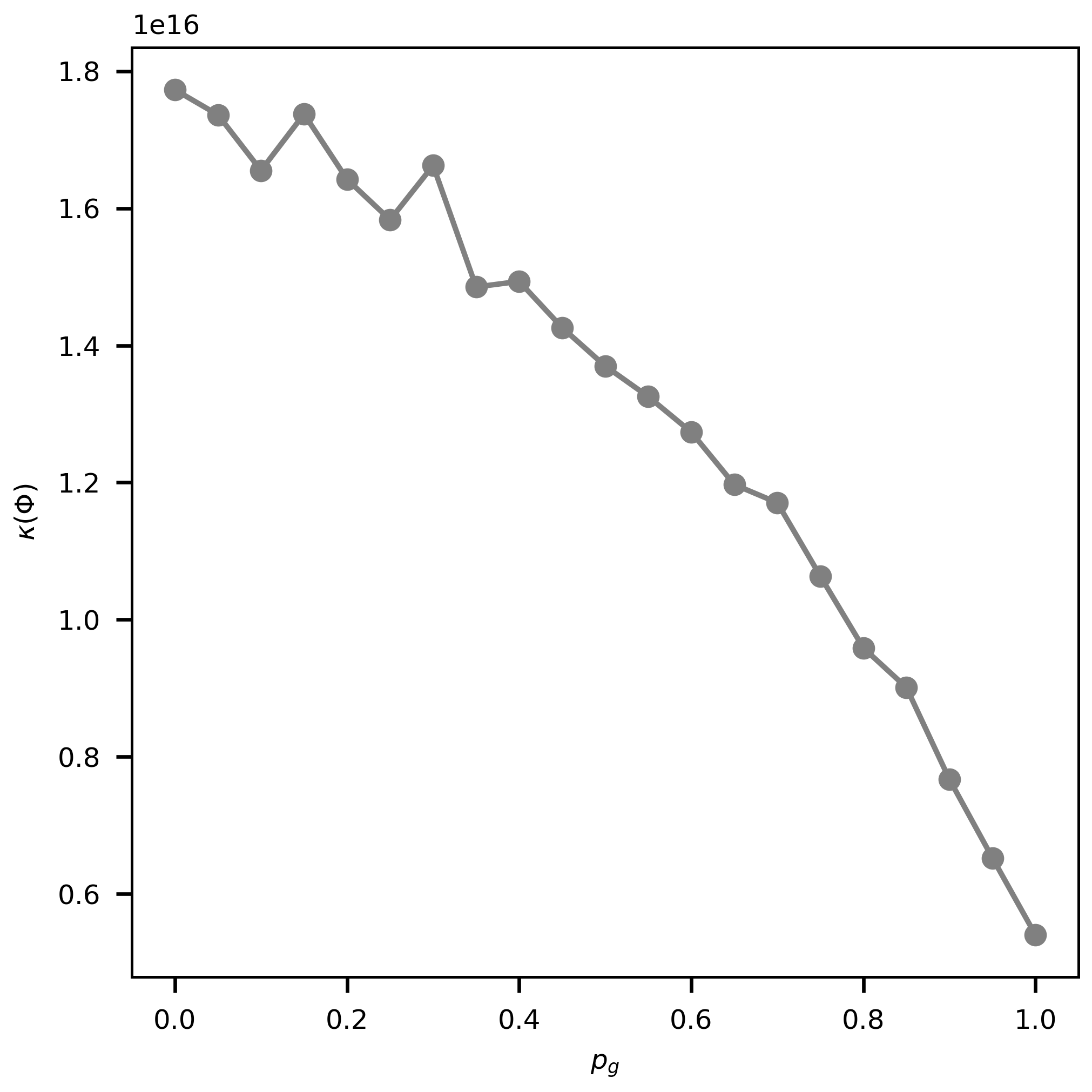}
    \caption{Top: Mean valid prediction time $\E[{\rm{VPT}}]$  as a function of the fraction $p_g$ of good features for different values of the regularization parameter $\beta$. Parameters are $D_r = 256$, $N = 50,000$. Internal weights are sampled with H\&R and $\Wsvd$ is employed with $\beta=0$. Bottom: Condition number $\kappa(\mathbf{\Phib})$ as a function of $p_g$ }
    \label{fig:evpt_pgood}
\end{figure}

We remark that the superior performance of UBayes over H\&R does not contradict previous results where a superior performance of H\&R was observed~\cite{MaGo25}. In this work, $\Wtrans$ was used with a non-zero regularization $\beta>0$, rather than $\Wsvd$ with $\beta=0$ as done here. Indeed, for nonzero regularization the presence of good features improves the performance of the surrogate map with internal weights sampled from H\&R as shown in Figure~\ref{fig:evpt_pgood} where we show how $\E[{\rm{VPT}}]$ increases as a function of the fraction of good features, $p_g$ for various values of the regularization parameter $\beta$ (the non-good features are sampled from the remaining (almost) linear and (almost) saturated regions with equal probability). It is seen that the relative increase in $\E[{\rm{VPT}}]$ from $p_g=0$ to $p_g=1$ is independent of the actual value of $\beta>0$ used. The improvement in the forecast skill occurs in synchrony with a decrease of the condition number of the feature matrix $\kappa(\Phib)$. 

\begin{figure*}[tbh]
    \centering
    \includegraphics[width=0.9\linewidth]{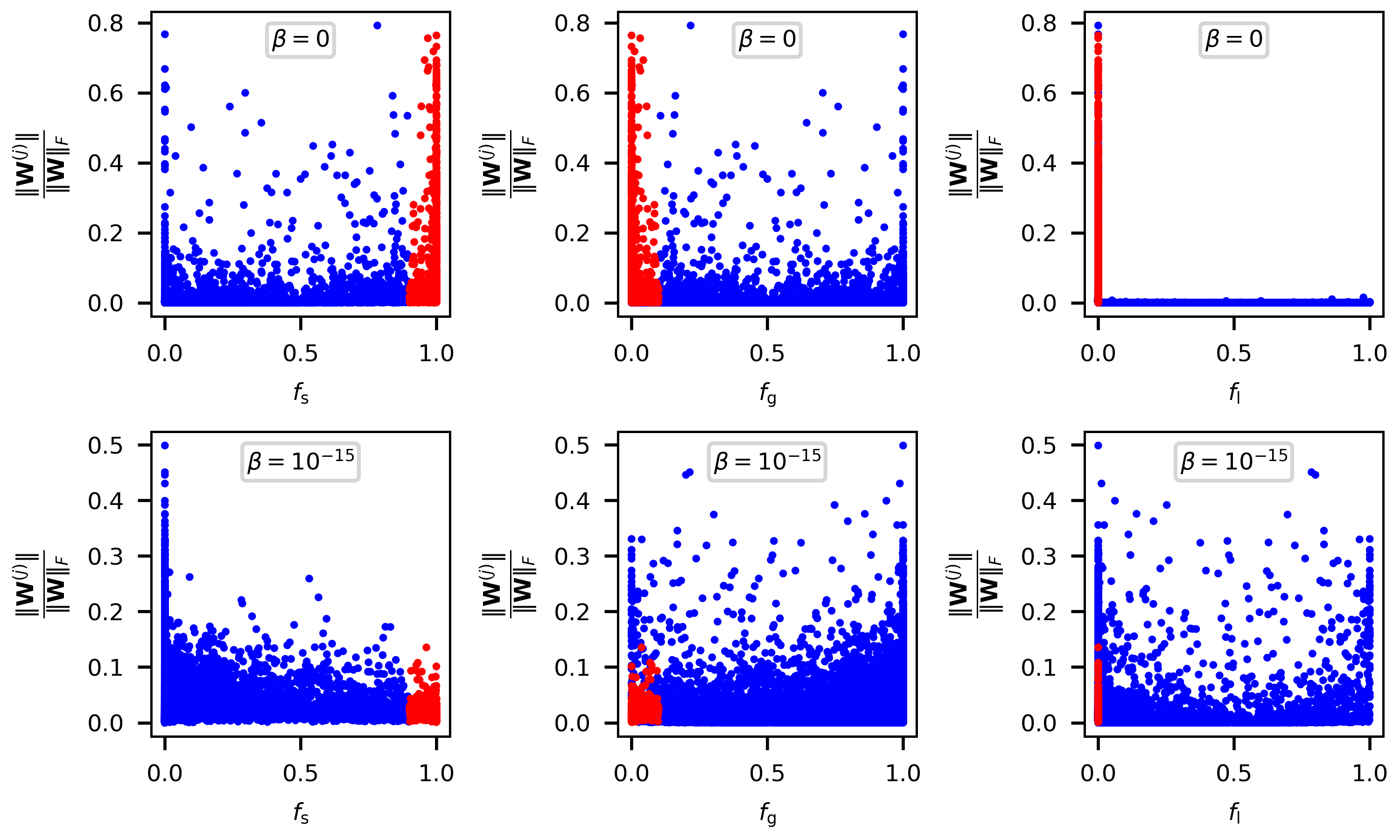}
    \caption{Normalised norms of columns of outer weights $\| \W^{(j)} \| / \|\W\|_F$ as a function of $f_s, f_g$ and $f_s$ for internal weights sampled using UBayes. Each point represents a single feature $j$ from one realisation. The non-regularized case $\beta = 0$ (top) is contrasted with the case of very small regularization with $\beta = 10^{-15}$ (bottom). The internal weights for $\beta=0$ and $\beta=10^{-15}$ were optimized independently. Features that are most saturated with $f_s(j)>0.9$ are labelled in red in all plots. Parameters are $D_r = 256$, $N = 50,000$ and we show results for $50$ realizations with $\W=\Wsvd$. }
    \label{fig:sat_killed}
\end{figure*}

In UBayes each feature typically explores linear, good and saturated regions of the domain, depending on the data point at which it is evaluated. For each of those regions we can record the fraction it is visited over the $N$ data points, which we called $f_l$, $f_g$ and $f_s$, respectively. Recall that these regions are only almost linear and almost saturated, and that the small degree of nonlinearity present in those features is sufficient to span a good approximation space achieving very high forecast skill. To illustrate how regularization favours good features we show in Figure~\ref{fig:sat_killed} the column norms of the outer weight matrix $\Wsvd$ for features the internal weights of which were drawn using UBayes. Small (normalized) outer weight column norms indicate that the least-square solution suppresses the feature associated with that column and that it is not significantly contributing to the surrogate map. We remark, that for $\beta=0$, features can attain very large weights of $\mathcal{O}(10^6)$. The weights are significantly reduced in norm for $\beta=10^{-15}$ to values of $\mathcal{O}(100)$. Figure~\ref{fig:sat_killed} shows how the nature of a feature, quantified by $f_{l,g,s}$ is weighted and how their contribution changes from the case of no regularization with $\beta=0$ to switching on a very small amount of regularization with $\beta=10^{-15}$. For $\beta=0$ the almost saturated features with $f_s\approx 1$ are assigned the largest weights and significantly contribute to the surrogate map. This increase of the weights for the (almost) saturated features implies a large weight for features that hardly ever explore the good region with $f_g\ll 1$. Large weights associated with (almost) saturated features, however, are not indicative of bad forecast skills as we saw in Figure~\ref{fig:compare_sampling_methods} where (almost) saturated features provide good forecast skill. The application of a very small amount of regularization with $\beta=10^{-15}$ is sufficient for the optimal outer weight solution $\W$ to suppress (almost) saturated features with $f_s \approx 1$. This is accompanied with a stark increase in the number of good features with $p_g\approx 1$. However, whereas the non-regularized solution suppresses (almost) linear features with $f_l\approx 0$ (in favour of (almost) saturated features), the non-zero regularization allows for the presence of features that explore more often the linear region. 

\begin{figure}[tbh]
    \centering
    \includegraphics[width=0.8\linewidth]{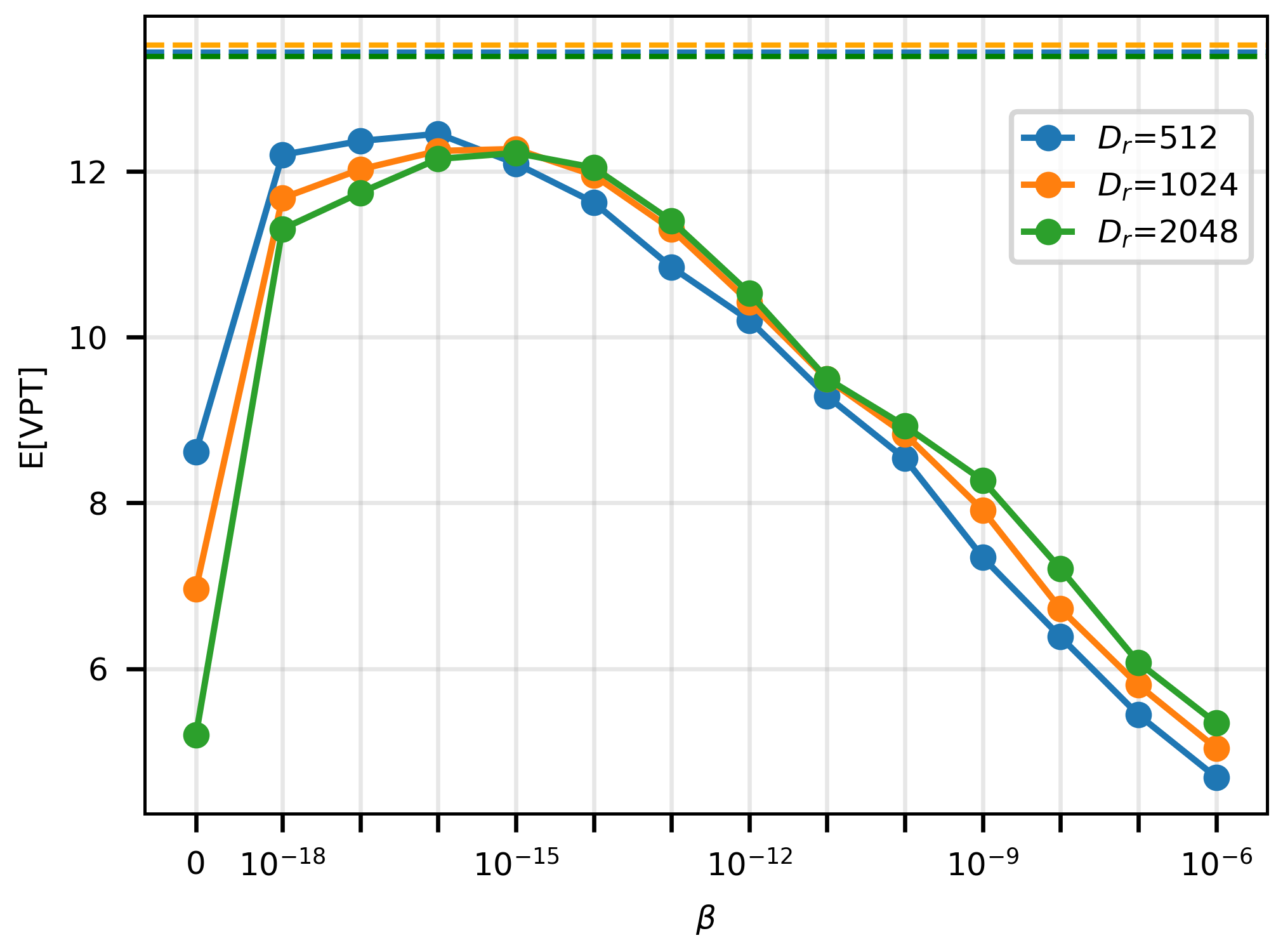}
    \caption{Mean valid prediction time $\E[{\rm{VPT}}]$ as a function of $\beta$ for several values of the feature dimension $D_r$ in the overparametrized regime with $N=1,000<DD_r$. Internal weights are sampled using H\&R. The dashed lines represent results for UBayes for each  $D_r = 512, 1024, 2048$ with $\E[{\rm{VPT}}]=13.4,13.5,13.4$ with $\beta=2.85\times 10^{-17}, 3.36 \times 10^{-17},1.00 \times 10^{-17}$, respectively.}
    \label{fig:beta_star_Dr}
\end{figure}

\begin{figure}[tbh]
    \centering
    \includegraphics[width=0.8\linewidth]{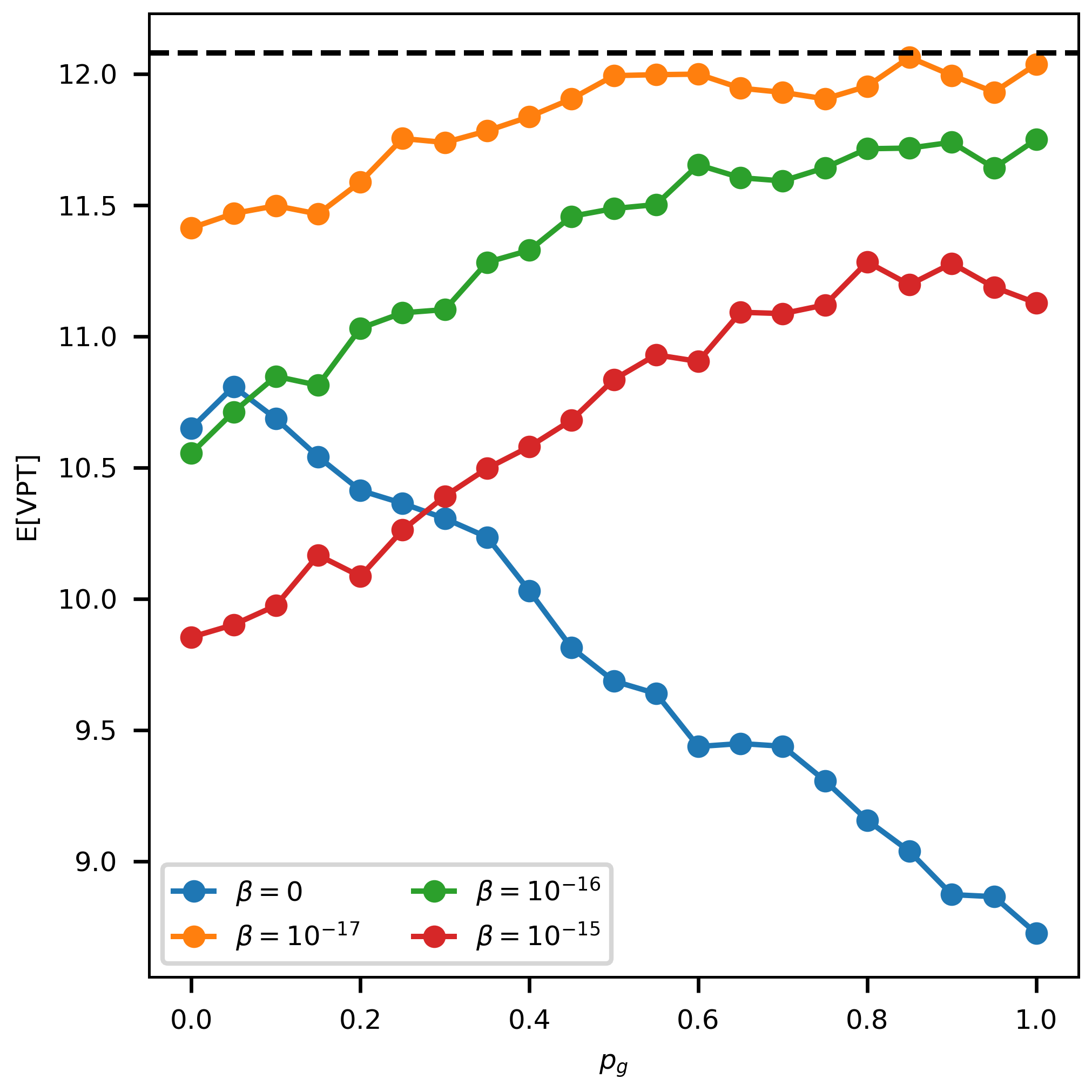}
    \caption{Mean valid prediction time $\E[{\rm{VPT}}]$ as a function of the fraction $p_g$ of good features for different values of the regularization parameter $\beta$ in the
slightly underparametrized regime close to the interpolation threshold with $N=806$ and $D_r=256$.  
Internal weights are sampled using H\&R and $\Wsvd$ is employed. The dashed lines represent results for UBayes.}
    \label{fig:interpolationthreshold}
\end{figure}

Regularization clearly has an effect on the respective significance of the almost saturated, almost linear and good features, and we showed that it promotes good features. This suggests that good features are desirable in the overparametrized regime $N<DD_r$, where regularization is required to find a unique solution, or in the underparametrized regime close to the interpolation threshold at $N=DD_r$, where regularization is required for numerical stability. Figure~\ref{fig:beta_star_Dr} shows $\E[{\rm{VPT}}]$ as a function of $\beta$ for several values of the feature dimension for the overparametrized case which requires a non-zero regularization for optimal generalization to achieve good forecast skill. The required regularization to obtain optimal forecast skill increases with the degree of overparametrization, i.e. with increasing values of $D_r$. The increased diversity of features obtained by sampling the internal weights using UBayes again achieves significantly better forecast skill with an $8\%$ improvement over H\&R sampling only good features. In the underparametrized case close to the interpolation threshold, however, Figure~\ref{fig:interpolationthreshold} clearly shows how nonzero regularization is required for numerical stability and how the forecast skill increases with the fraction of good features $p_g$ increasing. Moreover, in this case,  H\&R sampling with $p_g\approx 1$ achieves the same forecast skill as UBayes. 

%


\subsection{Choice of activation function}
\label{sec:activation}

We have already seen in the previous subsection that different activation functions perform differently depending on the dynamical context. In particular, weakly nonlinear, almost linear functions are preferable to learn a surrogate map from finely sampled data where the map is near-identity. Conversely, for large sampling times, nonlinear good features are preferable. 

\begin{figure}[tbh]
    \centering
    \includegraphics[width=0.8\linewidth]{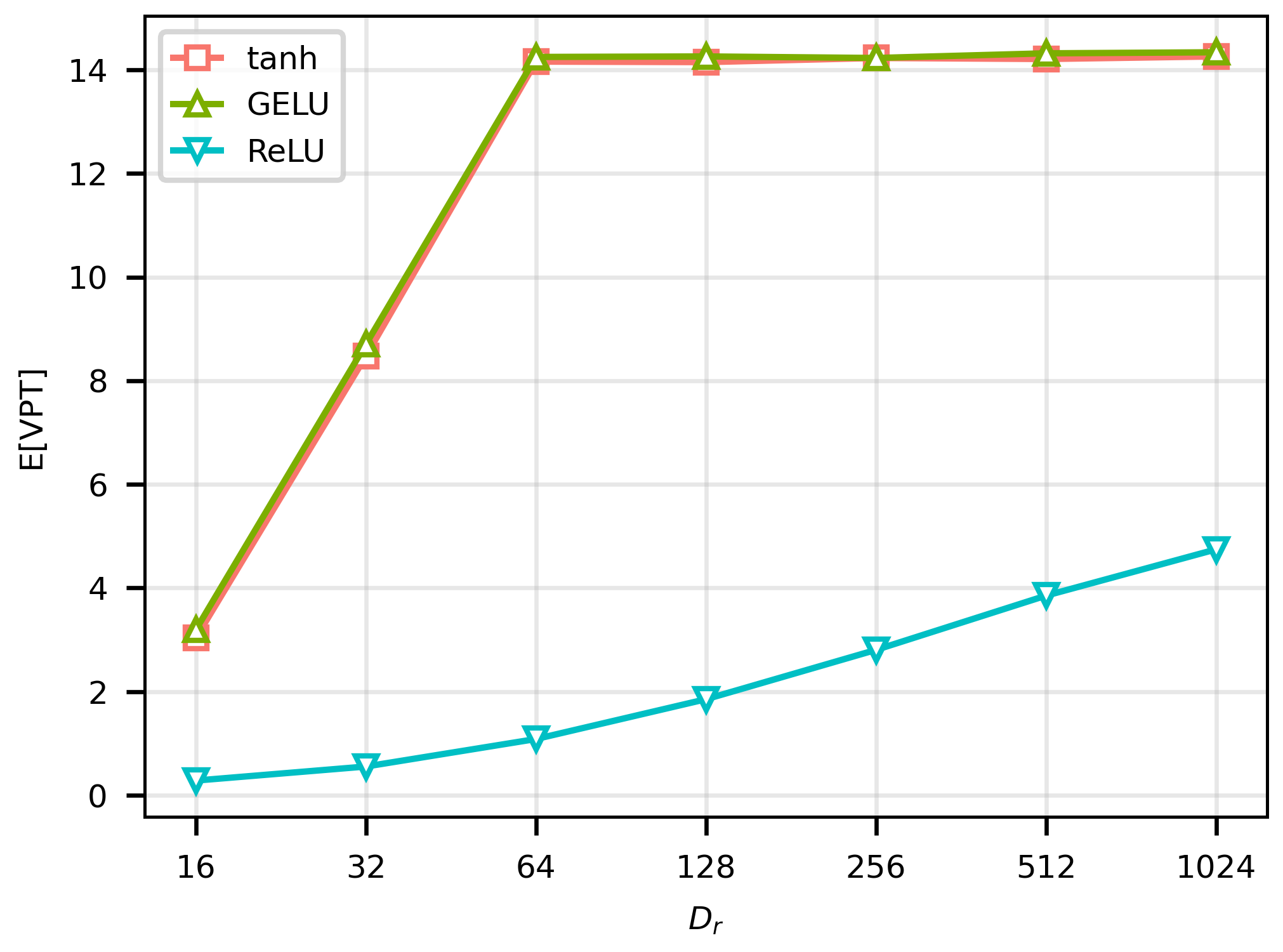}
    \caption{Mean valid prediction time $\E[{\rm{VPT}}]$ as a function of $D_r$ for three activation functions. Internal parameters were drawn using UBayes. Parameters are $N=50,000$ and we used $\Wsvd$ with $\beta=0$.}
    \label{fig:gelu_tanh_UBayes}
\end{figure}

We now investigate how the choice of the activation function impacts on the forecast skill when the full range of the activation function is sampled. We consider here $\sigma(x)=\tanh(x)$, $\sigma(x)={\rm{ReLU}}(x)$ and $\sigma(x)={\rm{GELU}}(x)$ as defined in Section~\ref{sec:activation}. Building on our results above on the preferred sampling method for the internal weights and the superior singular-value decomposition solution of the outer weights, we consider internal weights sampled from UBayes and an outer weight matrix $\Wsvd$ with $\beta=0$. For the ${\rm{GELU}}$ activation function we also optimize for where the function is centred, i.e. optimize for $c$ in ${\rm{GELU}}(x+c)$. Figure~\ref{fig:gelu_tanh_UBayes} shows the mean valid prediction time $\E[{\rm{VPT}}]$ as a function of the feature dimension $D_r$ for the three activation functions. It is seen that the ${\rm{ReLU}}$-function, which consists of only linear and saturated regions, performs significantly worse than both $\tanh$ and ${\rm{GELU}}$, consistent with results on the detrimental effect of linear and saturated features~\cite{MaGoNi26,MaGo25} and our discussion in Section~\ref{sec:sampling}. The absence of any good features still allows for the approximation of the surrogate map, however, it is seen that one requires a much larger number of features to achieve the same forecast skill $\E[{\rm{VPT}}]$. Once a sufficiently large region of nonlinear features is available for the data to explore (with sufficient diversity) as is the case for both $\tanh$ and ${\rm{GELU}}$, the choice of activation function is not relevant and both methods yield the same forecast skill $\E[{\rm{VPT}}]$ for the values of the feature dimension $D_r$ as seen in Figure~\ref{fig:gelu_tanh_UBayes}. 

%


\section{Discussion and outlook}
\label{sec:discussion}

We found that the significant improvement in the one-step map accuracy (measured by the training data mismatch) achieved by the singular value decomposition solution $\Wsvd$ without regularization translated into a significantly improved forecast skill when run autoregressively. Generally, it is not clear that an improved training error of the one-step map implies an improved forecast skill. In particular, two learned surrogate maps with the same training error may have significantly varying forecast skill when run autoregressively depending on how they project onto the unstable directions of the dynamics. 

Our work suggests several guidelines to increase the forecast skill of a surrogate map obtained from RFMs. First, to solve the least-square problem, the singular value decomposition of the feature matrix allows for a significant increase of forecast skill compared to other numerical methods based on the normal equation of the optimization problem. Second, if computational resources and time-to-train are not an issue, sampling using Bayesian optimization generates more diverse samples and leads to higher forecast skill compared to the cheaper H\&R sampling algorithm, in particular for smaller feature dimensions where the forecast skill has not yet saturated. By utilizing these two guidelines, we achieved forecast skills that significantly surpassed current benchmarks. Regarding the choice of the activation function, we found that provided the activation function contains a sufficiently large nonlinear range, our experiments did not suggest that the choice matters.

We further found that if H\&R is used, for computational ease, then the choice of features sampled from matters, in particular for small feature dimensions where the forecast skill has not yet saturated. We found that standard RFMs should use almost linear features rather than good features for small sampling times when the surrogate map is close to near-identity. Conversely, for large sampling times, when the surrogate map is highly nonlinear, good features that cover the nonlinear region of the activation function provide significant forecast skill improvement. The superior performance of weakly nonlinear, almost linear features for small feature dimensions carries over to RFMs with skip connections for the L63 system (not shown) for which the vector field is also close to linear. For more complex dynamical systems, good features are expected to outperform almost linear features.    

The H\&R sampling method is significantly more time-efficient compared to UBayes, because
no hyperparameter optimization is required. For example, training the weights for UBayes with $\Wsvd$ for $D_r = 256$ and $N = 50,000$, UBayes took approximately 4 hours of wall-clock time on 96 CPU cores (two nodes of Intel Xeon Platinum 8274 Cascade Lake processors) on the Gadi supercomputer on the National Computational Infrastructure, Australia. Conversely, sampling using the H\&R algorithm took only $0.0043$ seconds per realization. Once the weights are determined, obtaining $\E[{\rm{VPT}}]$ over $500$ realizations took 2 minutes on a MacBook Pro with an M5 10-core chip.

We have considered here noise-free observations and assumed that the full state is observed. This allowed us to focus on the numerical aspects of the numerical solver of the least-square method and the sampling method for the internal weights. We remark that observational noise can be controlled by either employing a denoising procedure using splines~\cite{KaKuBr20} or via data assimilation~\cite{GottwaldReich21a}. Further,  delay embedding  may be used to deal with the important situation of partial observations~\cite{GottwaldReich21}. 


\begin{acknowledgments}
GAG and PM acknowledge support from the Australian Research Council, Grant No. DP220100931.
\end{acknowledgments}

\bibliography{references}

\end{document}